\documentclass[journal]{IEEEtran}
\ifdefined\pdfminorversion
\fi
\usepackage[nocompress]{cite}
\usepackage{amsmath,amssymb,amsfonts}
\usepackage{graphicx}
\graphicspath{{figures/}}
\usepackage{textcomp,nicefrac}
\usepackage{url}
\usepackage{booktabs}
\usepackage{siunitx}
\usepackage{bm}
\usepackage{tabularx}
\usepackage{xcolor}
\usepackage[hidelinks]{hyperref}
\hypersetup{
  pdftitle={MuTEA-JAD: Joint Angle-Displacement Reconstruction with a Student-t Likelihood for Muon Scattering Tomography},
  pdfauthor={Ting Wang, Yu Wang, Shaofeng Zhang, Zhihang Yao, Gefeng Zhang, Zhiyong Zhang, Shubin Liu},
  pdfsubject={IEEE Transactions on Instrumentation and Measurement},
  pdfkeywords={Joint angle-displacement reconstruction, muon scattering tomography, muon trajectory estimation, Student-t likelihood}
}
\begin{document}

\title{MuTEA-JAD: Joint Angle–Displacement Reconstruction with a Student-\(t\) Likelihood for Muon Scattering Tomography}
\author{Ting~Wang, Yu~Wang*, Shaofeng~Zhang, Zhihang~Yao, Gefeng~Zhang,
        Zhiyong~Zhang, and Shubin~Liu%
\thanks{This work was supported by the Young Scientists Fund of the National Natural Science Foundation under Grant 12205297 and the National Science Fund for Distinguished Young Scholars under Grant 12025504. \textit{(Corresponding author: Yu Wang.)}}%
\thanks{Ting Wang, Yu Wang, Gefeng Zhang, Zhiyong Zhang, and Shubin Liu are with the Department of Modern Physics, University of Science and Technology of China, Hefei 230026, China (e-mail: wyu0725 AT ustc.edu.cn).}%
\thanks{Shaofeng Zhang, Zhihang Yao, and Shubin Liu are with the School of Nuclear Science and Technology, University of Science and Technology of China, Hefei 230026, China.}}

\newif\ifTIMsubmitted
\TIMsubmittedfalse
\definecolor{preprintred}{HTML}{C00000}
\newcommand{\preprintheader}{%
  \hfil\raisebox{0pt}[0pt][0pt]{%
    \parbox[b]{\dimexpr\textwidth-32pt\relax}{%
    \centering\color{preprintred}\small\bfseries
\ifTIMsubmitted
  This work has been submitted to the IEEE for possible publication.\\
  Copyright may be transferred without notice, after which this version may no longer be accessible.
\else
  \textcopyright~2026 The Authors. This preprint has not been peer reviewed.\\
  The authors plan to submit this manuscript to \textit{IEEE Transactions on Instrumentation and Measurement}.
\fi
    }}\hfil\llap{\normalfont\footnotesize\thepage}}
\makeatletter
\def\ps@preprint{%
  \let\@oddhead\preprintheader\let\@evenhead\preprintheader
  \let\@oddfoot\@empty\let\@evenfoot\@empty}
\makeatother
\pagestyle{preprint}
\maketitle
\thispagestyle{preprint}

\begin{abstract}
Muon scattering tomography exploits the multiple Coulomb scattering of muons to probe the internal structure and material composition of objects. Accurate reconstruction requires a suitable description of muon trajectories and the scattering accumulated along them. This paper proposes MuTEA-JAD for three-dimensional scattering density reconstruction. Voxel scattering contributions accumulated along MuTEA-estimated muon trajectories enter the scale matrix of a four-dimensional Student-\(t\) likelihood. The likelihood jointly models the measured scattering angles and transverse displacements, allowing for correlations and heavy tails. The reconstruction uses spatially regularized maximum a posteriori estimation under a nonnegativity constraint.
 In Geant4 simulations without shielding, the MuTEA-JAD reconstructions showed a \SI{5}{\milli\metre}-diameter hole and a \SI{2}{\milli\metre}-wide slit in tungsten targets. With stainless steel shielding, the \SI{5}{\milli\metre}-wide slit remained visible. Prototype measurements of the same targets after \SI{48}{\hour} showed a discernible \SI{2}{\milli\metre}-wide slit without shielding and a \SI{5}{\milli\metre}-wide slit with shielding. Under shielding, MuTEA-JAD also reconstructed a lead--tungsten character pattern and distinguished flour from the surrounding sand. Unshielded letters made of \SI{2}{\milli\metre}-wide copper strips were recognizable after \SI{24}{\hour}. These results indicate that MuTEA-JAD can distinguish materials and reveal millimeter-scale features under the conditions tested.

\end{abstract}


\section{Introduction}
\label{sec:introduction}
\IEEEPARstart {C}{osmic}-ray muons are produced primarily through the decay of charged pions and kaons in atmospheric showers~\cite{bib1}. Their natural abundance and high penetrating power make them well suited for the nondestructive inspection of large, dense objects. The two main approaches to muon imaging are transmission imaging and muon scattering tomography (MST). Transmission imaging estimates the mass thickness of the material along muon trajectories by measuring the attenuation of the muon flux.
Applications include the study of pyramids~\cite{bib2}, volcanoes~\cite{bib3,bib4}, underground cavities and ore bodies~\cite{bib5,bib6,bib7}, archaeological structures~\cite{bib8,bib9,bib10}, and industrial facilities~\cite{bib11,bib12,bib13}.
MST reconstructs the material distribution within an object using scattering angles and transverse displacements derived from incoming and outgoing muon tracks. In 2003, researchers at Los Alamos National Laboratory (LANL) developed an MST technique to detect special nuclear materials (SNM) in cargo containers~\cite{bib14}. Subsequent studies explored its applications in cargo screening~\cite{bib15} and nuclear material identification~\cite{bib16,bib17}.

The point of closest approach (PoCA) method~\cite{bib18} approximates multiple scattering along the muon path as a single deflection where the extrapolated incoming and outgoing tracks are closest. Although computationally efficient, PoCA may place the scattering point outside the actual scattering region or even beyond the imaging volume. The maximum-likelihood scattering and displacement (MLSD) method~\cite{bib19} estimates voxel scattering densities from scattering angles and transverse displacements using a path-dependent response matrix. Maximum a posteriori (MAP) estimation~\cite{bib20} incorporates prior constraints, while Gaussian scale mixture (GSM) models~\cite{bib21} account for heavy-tailed distributions. These statistical methods rely on the estimated muon trajectory inside the object to identify the traversed voxels and determine the path length within each voxel. Trajectory estimation errors can therefore degrade reconstruction accuracy.

To address this problem, we previously proposed MuTEA~\cite{bib22}, which estimates the most probable muon trajectory inside an object from the incoming and outgoing tracks. MuTEA-PoCA uses this trajectory to refine the location of the equivalent scattering point. However, it still relies on the single-scattering assumption and does not fully exploit the scattering contributions of individual path segments.

Under the small-angle approximation, the scattering angle accumulates along the muon trajectory, whereas the transverse displacement additionally depends on the distance from each scattering location to the downstream reference plane. Jointly modeling these two observables therefore provides information about scattering depth. Classical Fermi--Eyges transport theory~\cite{bib23} describes their correlation using a joint Gaussian distribution. However, the measured scattering-angle distributions exhibit heavier tails than predicted by the Gaussian model. Moli\`ere theory~\cite{bib24} accounts for the non-Gaussian tails of the angular distribution, but deriving a joint likelihood for the measured angles and displacements from scattering cross sections also requires modeling the incident muon momentum spectrum and detector response.

To exploit the spatial information in MuTEA-estimated trajectories, this study proposes a joint angle--displacement reconstruction method (MuTEA-JAD). The method assigns scattering contributions to the voxels traversed by each MuTEA-estimated trajectory. It uses the length of each path segment and the longitudinal distance from its center to the downstream reference plane to model each voxel’s contribution to the scattering-angle variance, the lateral-displacement variance, and the covariance between them. The model thus incorporates information about both transverse structure and depth. A four-dimensional Student-\(t\) likelihood jointly models the projected scattering angles and transverse displacements while accounting for their correlations and the observed heavy tails. The three-dimensional distribution of scattering density is then reconstructed using maximum a posteriori estimation with a spatial prior and a nonnegativity constraint. The imaging performance of MuTEA-JAD was evaluated through Geant4 simulations and cosmic-ray muon imaging experiments with and without stainless steel shielding.

\section{Principle of Muon Scattering Tomography}
\begin{figure}[htb]
  \centerline{\includegraphics[width=3.5in]{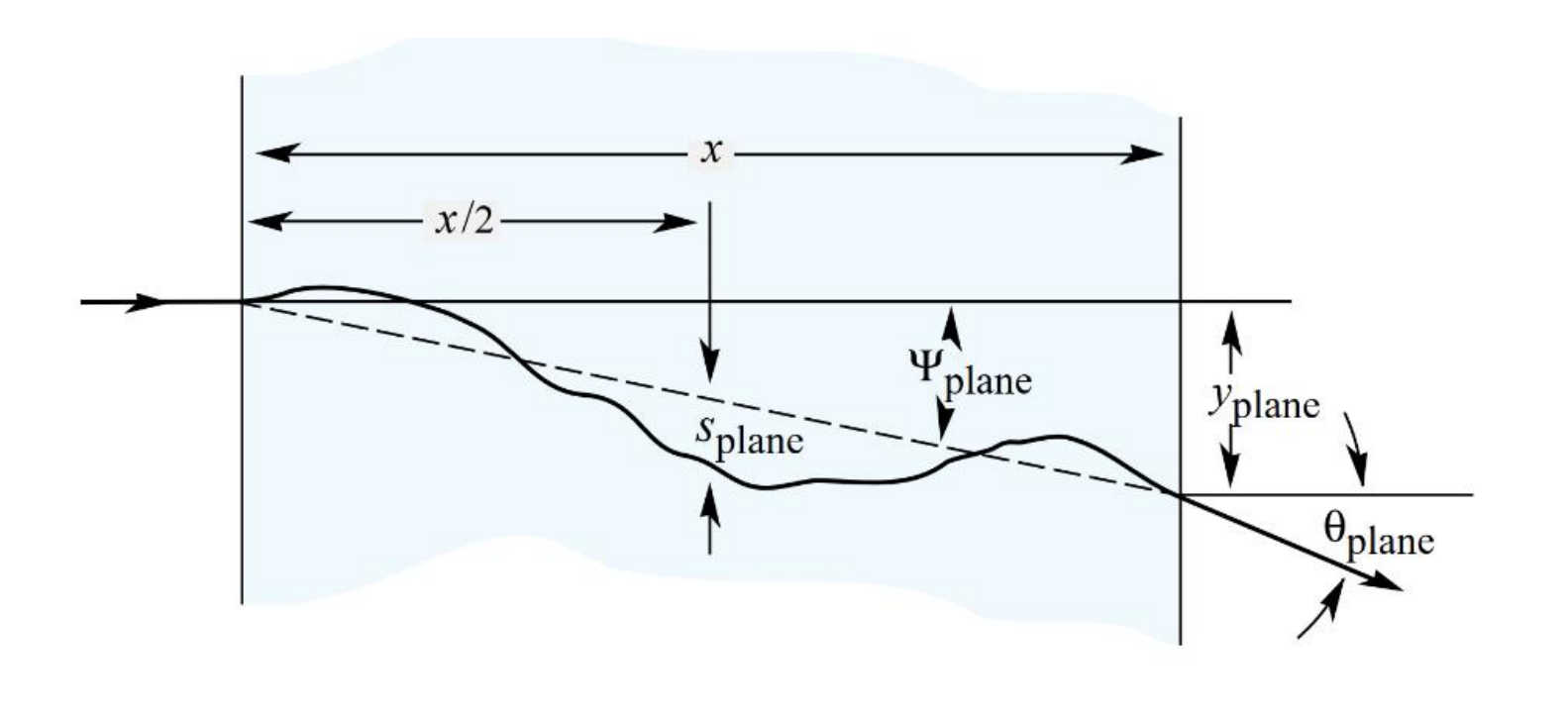}} 
  \caption{Parametric Model for Multiple Coulomb Scattering~\cite{bib25}}
  \label{fig0}
\end{figure}

When a muon traverses matter, it undergoes Coulomb scattering in the electric fields of atomic nuclei and electrons. Most interactions produce small angular deflections, while occasional large-angle deflections give rise to non-Gaussian tails in the scattering-angle distribution. The cumulative effect of these interactions changes the muon’s exit direction and produces a transverse displacement relative to the straight-line extrapolation of its incident track, as shown in \figurename~\ref{fig0}. 

Under the small-angle approximation, the central part of the projected scattering-angle distribution can be approximated by a zero-mean Gaussian, whose root-mean-square width is given by the modified multiple-scattering approximation~\cite{bib26}:
\begin{equation}
\sigma_{\theta}
=
\frac{\SI{13.6}{\mega\electronvolt}}{\beta_\mu p_\mu c}\,
\sqrt{\frac{L_{\mathrm{mat}}}{L_{\mathrm{rad}}}}
\left[
1+0.038\ln\left(
\frac{L_{\mathrm{mat}}}{L_{\mathrm{rad}}}
\right)
\right]
\end{equation}

where $p_\mu$ is the muon momentum, $\beta_\mu c$ is its velocity. Here, $L_{\mathrm{mat}}$ is the path length through the material. The radiation length is $L_{\mathrm{rad}}=X_0/\rho_{\mathrm{mass}}$, where $X_0$ is the mass radiation length and $\rho_{\mathrm{mass}}$ is the material density. For a given muon momentum and path length, materials with shorter radiation lengths produce broader scattering-angle distributions. This dependence underlies material discrimination using muon scattering.

For image reconstruction, a linear relationship between the projected scattering-angle variance and the path length in a homogeneous material is assumed. For \(\beta_\mu \approx 1\) and a reference muon momentum \(p_0\), the scattering density is defined as

\begin{equation}
\lambda \equiv
\left(
\frac{\SI{13.6}{\mega\electronvolt}}{p_0c}
\right)^2
\frac{1}{L_{\mathrm{rad}}}
\end{equation}

The projected scattering-angle variance for a muon with momentum $p_\mu$ can then be approximated by
\begin{equation}
\sigma_\theta^2
\simeq
\lambda L_{\mathrm{mat}}
\left(
\frac{p_0}{p_\mu}
\right)^2
\end{equation}

Thus, $\lambda$ quantifies the scattering strength of a material and provides the basis for image reconstruction and material identification in MST.

\section{MuTEA-JAD Reconstruction Method}

\subsection{MuTEA Trajectory Estimation and Joint Observation Construction}

\begin{figure}[htb]
  \centerline{\includegraphics[width=3in]{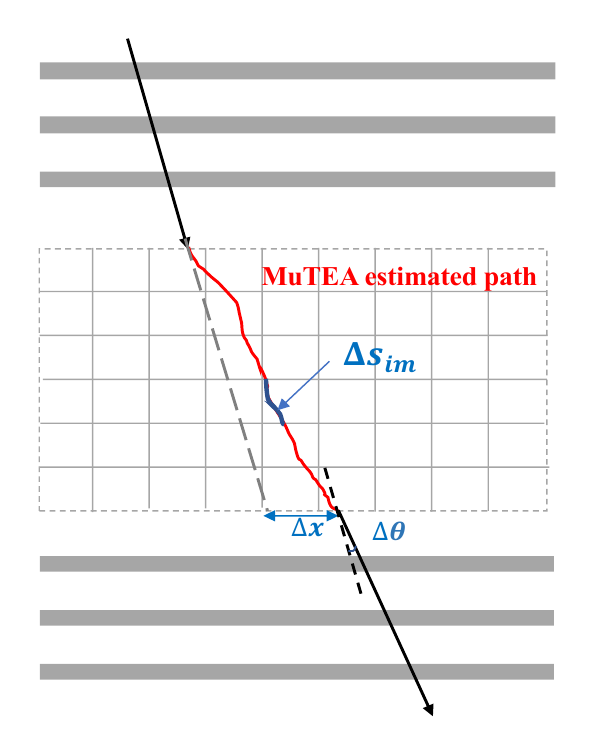}} 
  \caption{MuTEA-estimated muon trajectory and angle–displacement observables}
  \label{fig1}
\end{figure}

\figurename~\ref{fig1} illustrates the principle of muon trajectory estimation with MuTEA~\cite{bib22}. The incoming and outgoing muon tracks are measured by the upstream and downstream tracking modules, respectively. These tracks determine the muon position and direction at the entry and exit planes of the imaging volume. Given these boundary conditions, MuTEA applies Bayesian inference based on a multiple Coulomb scattering model to obtain the joint posterior distribution of the muon position and direction at each depth. The positions corresponding to the posterior maxima at successive depths define the estimated three-dimensional trajectory. The estimated trajectory is used to identify the voxels traversed by the muon and calculate the path length $\Delta s_{im}$  within each voxel.

For the \(i\)-th muon event, the upstream and downstream tracks are expressed in the experimental coordinate system  as:
\begin{equation}
q_{p,i}^{\kappa}(z)=k_{p,i}^{\kappa}z+b_{p,i}^{\kappa},
\qquad p\in\{x,y\},\quad \kappa\in\{\mathrm{up},\mathrm{down}\}
\label{eq1}
\end{equation}

where \(q_{x,i}^{\kappa}(z)=x_i^{\kappa}(z)\) and \(q_{y,i}^{\kappa}(z)=y_i^{\kappa}(z)\). The coefficients \(k_{p,i}^{\kappa}\) and \(b_{p,i}^{\kappa}\) are the slope and intercept in projection \(p\) for the upstream or downstream track \(\kappa\).

Let \(z_{\mathrm{high}}\) and \(z_{\mathrm{low}}\) denote the upper and lower boundaries of the imaging volume along the \(z\) direction, respectively. The downstream detector plane closest to the sample is selected as the lower boundary. The entry and exit points are obtained by extrapolating the incoming and outgoing tracks to \(z_{\mathrm{high}}\) and \(z_{\mathrm{low}}\), respectively.

MuTEA estimates the muon trajectory separately in the \(x\)--\(z\) and \(y\)--\(z\) projection planes. In each projection, the entry and exit states are transformed from the global coordinate system \((p,z)\) to a local coordinate system \((x',z')\), where \(p\in\{x,y\}\). The local origin is located at the entry point, and the positive \(z'\)-axis is aligned with the projected incoming direction. The rotation angle \(\psi_{p,i}\) is defined as the directed angle from the positive global \(z\)-axis to the positive local \(z'\)-axis, with positive angles measured toward increasing \(p\). Since the muons travel toward decreasing global \(z\), the rotation angle is given by

\begin{equation}
\psi_{p,i}=\arctan k_{p,i}^{\mathrm{up}}+\pi
\end{equation}

In the local coordinate system, both the transverse coordinate and the trajectory slope at the entry point are zero. The exit boundary conditions are specified by the local coordinates \((x'_{\mathrm{mo}},z'_{\mathrm{mo}})\) of the exit point and the projected scattering angle

\begin{equation}
\theta_{\mathrm{mo}}
=\arctan k_{p,i}^{\mathrm{down}}
-\arctan k_{p,i}^{\mathrm{up}}
\end{equation}

Given these boundary conditions, MuTEA estimates the projected trajectory as

  \begin{equation}
\begin{aligned}
F_{p,i}(z')={}&
\frac{\theta_{\mathrm{mo}}z'_{\mathrm{mo}}-2x'_{\mathrm{mo}}}
{(z'_{\mathrm{mo}})^3}(z')^3\\
&+\frac{3x'_{\mathrm{mo}}-\theta_{\mathrm{mo}}z'_{\mathrm{mo}}}
{(z'_{\mathrm{mo}})^2}(z')^2
\end{aligned}
  \end{equation}

where the projection and event indices on the right-hand side are omitted for brevity. To combine the scattering trajectories in the two projection planes, a common normalized path parameter \(\tau\in[0,1]\) is introduced, such that the local depth in each projection satisfies \(z'=\tau z'_{\mathrm{mo},p,i}\). The local trajectories are transformed into the global coordinate system through rotation and translation:

  \begin{equation}
\begin{bmatrix}
q_{p,i}(\tau)\\
z_{p,i}(\tau)
\end{bmatrix}
=
\begin{bmatrix}
q_{p,i}^{\mathrm H}\\
z_{\mathrm{high}}
\end{bmatrix}
+
\begin{bmatrix}
\cos\psi_{p,i} & \sin\psi_{p,i}\\
-\sin\psi_{p,i} & \cos\psi_{p,i}
\end{bmatrix}
\begin{bmatrix}
F_{p,i}(\tau z'_{\mathrm{mo},p,i})\\
\tau z'_{\mathrm{mo},p,i}
\end{bmatrix}
  \end{equation}

  Here, \(q_{p,i}^{\mathrm H}\) is the transverse coordinate of the incident track extrapolated to the upper boundary. At each common value of \(\tau\), the three-dimensional trajectory is constructed using the transverse coordinates of the two projections and the average of their longitudinal coordinates.
  
  \begin{equation}
\mathbf r_i(\tau)=
\begin{bmatrix}
x_i(\tau)\\
y_i(\tau)\\
\bar z_i(\tau)
\end{bmatrix}
=
\begin{bmatrix}
q_{x,i}(\tau)\\
q_{y,i}(\tau)\\
[z_{x,i}(\tau)+z_{y,i}(\tau)]/2
\end{bmatrix}
  \end{equation}

  The imaging volume is divided into \(N_x\times N_y\times N_z\) voxels. The layer thickness along the \(z\) direction and the center of layer \(m\) are given by

 \begin{equation}
h_z=\frac{z_{\mathrm{high}}-z_{\mathrm{low}}}{N_z},
\qquad
z_m=z_{\mathrm{low}}+\left(m+\frac12\right)h_z
  \end{equation}

To obtain the trajectory position at each layer center, Newton iteration is used to solve \(\bar z_i(\tau_{im})=z_m\). The corresponding trajectory point is

 \begin{equation}
\mathbf r_{im}=
\begin{bmatrix}
x_i(\tau_{im})\\
y_i(\tau_{im})\\
z_m
\end{bmatrix}
=
\begin{bmatrix}
x_i(z_m)\\
y_i(z_m)\\
z_m
\end{bmatrix}
  \end{equation}

where \(x_i(z)\) and \(y_i(z)\) denote the transverse coordinates of the trajectory parameterized by the global longitudinal coordinate \(z\). The trajectory segment within layer \(m\) is assigned to the voxel containing \(\mathbf r_{im}\), and its path length is approximated by
\begin{equation}
\Delta s_{im}\simeq h_z\sqrt{
1+\left[\frac{\mathrm d x_i}{\mathrm d z}(z_m)\right]^2
+\left[\frac{\mathrm d y_i}{\mathrm d z}(z_m)\right]^2}
  \end{equation}

  The trajectory slopes are obtained by numerical differentiation of the trajectory positions at the layer centers. The trajectory positions, voxel assignments, and segment lengths are determined before density inversion and remain fixed throughout the reconstruction.

The same pair of incident and outgoing tracks is used to calculate the scattering angle and transverse displacement. The lower boundary of the imaging volume serves as the displacement reference plane, with \(z_{\mathrm{ref}}=z_{\mathrm{low}}\). In each projection, the scattering angle and transverse displacement are defined as

\begin{equation}
\begin{aligned}
\theta_{p,i}
&=
\arctan k_{p,i}^{\mathrm{down}}
-\arctan k_{p,i}^{\mathrm{up}}
\\[4pt]
\Delta q_{p,i}
&=q_{p,i}^{\mathrm{down}}(z_{\mathrm{ref}})
-q_{p,i}^{\mathrm{up}}(z_{\mathrm{ref}})
\end{aligned}
\label{eq:joint_observation}
\end{equation}

The scattering angles and transverse displacements in the two projection planes form the four-dimensional joint observation vector for the \(i\)-th muon event:

\begin{equation}
\mathbf{v}_i
=
\left(
\theta_{x,i},
\Delta x_i,
\theta_{y,i},
\Delta y_i
\right)^{\mathsf{T}}
\label{eq:joint_observation_vector}
\end{equation}


\subsection{Joint Angle–Displacement Scattering Model}
The scattering angle and transverse displacement are correlated observables arising from the same multiple Coulomb scattering process. A joint statistical model is therefore employed to relate these observables to the voxel scattering densities.

The estimated trajectory is divided into path segments on a three-dimensional voxel grid. For the \(i\)-th muon event, the contribution of the \(m\)-th path segment to the projected scattering-angle variance is modeled as
\begin{equation}
\sigma_{\theta,im}^{2} \simeq \rho_{j(i,m)}\Delta s_{im},
\end{equation}

where \(\rho_{j(i,m)}\) denotes the effective scattering density of the voxel associated with the \(m\)-th path segment, and \(\Delta s_{im}\) is the length of that segment.

In Fermi–Eyges small-angle transport theory~\cite{bib23}, the scattering angle accumulates from small deflections along the trajectory, while the transverse displacement also depends on the longitudinal distance from each deflection to the reference plane. First consider a trajectory incident nearly parallel to the longitudinal axis. Let \(\zeta\) denote the longitudinal coordinate, increasing in the incident direction, and let the reference plane be located at \(\zeta=D\). Taking the incident direction as the angular reference and the straight-line extrapolation of the incident track as the displacement reference gives:

\begin{equation}
\vartheta(D)\simeq \int_0^D \mathrm d\vartheta(\zeta),
\qquad
\Delta d(D)\simeq \int_0^D (D-\zeta)\,\mathrm d\vartheta(\zeta)
\end{equation}

Here, \(\vartheta(D)\) is the cumulative projected deflection relative to the incident direction, and \(\Delta d(D)\) is the displacement at the reference plane relative to the straight-line extrapolation of the incident track. The increment \(\mathrm d\vartheta(\zeta)\) is the local angular deflection, and \(D-\zeta\) is the remaining longitudinal distance to the reference plane. For the same projected angular deflection, scattering farther from the reference plane produces a larger transverse displacement magnitude at that plane.

In the discretized near-axis model, the displacement due to scattering in segment \(m\) is approximated by:

\begin{equation}
    \delta d_{p,m}\simeq L_m\,\delta\theta_{p,m},
\qquad
L_m=z_{\mathrm{ref}}-z_m
\end{equation}

To characterize the fluctuations in scattering angle and transverse displacement and their correlation, an angle–displacement covariance matrix is introduced for the subsequent joint statistical model.
For a single projection, the two-dimensional contribution of path segment \(m\) to the observation vector is \(\delta\mathbf{v}_m^{(p)}=(\delta\theta_{p,m},\delta d_{p,m})^{\mathsf{T}}\).
Under the zero-mean assumption, substituting \(\delta d_{p,m}\simeq L_m\delta\theta_{p,m}\) into the covariance definition gives:

\begin{equation}
\begin{aligned}
\Delta\bm{\Sigma}_m^{(p)}
&\simeq \mathbb{E}[\delta\mathbf{v}_m^{(p)}(\delta\mathbf{v}_m^{(p)})^{\mathsf{T}}]\\[4pt]
&=
\begin{bmatrix}
\mathbb{E}[\delta\theta_{p,m}^2] &
\mathbb{E}[\delta\theta_{p,m}\delta d_{p,m}]\\
\mathbb{E}[\delta d_{p,m}\delta\theta_{p,m}] &
\mathbb{E}[\delta d_{p,m}^2]
\end{bmatrix}\\[6pt]
&=\sigma_{\theta,m}^2
\begin{bmatrix}
1 & L_m\\
L_m & L_m^2
\end{bmatrix}
\end{aligned}
\end{equation}

The angular variance, angle–displacement covariance, and displacement variance are \(\sigma_{\theta,m}^{2}\), \(L_m\sigma_{\theta,m}^{2}\), and \(L_m^2\sigma_{\theta,m}^{2}\), respectively. Their distance weights \(1\), \(L_m\), and \(L_m^2\) correspond to the zeroth, first, and second distance-weighted moments of the scattering power in Fermi–Eyges transport theory~\cite{bib23}. Under the projection approximation above, the angular increments in the two projection planes are further assumed to have equal variances and to be uncorrelated. Defining the four-dimensional angle–displacement increment as \(\delta\mathbf{v}_m=(\delta\theta_{x,m},\delta d_{x,m},\delta\theta_{y,m},\delta d_{y,m})^{\mathsf{T}}\), the covariance contribution of the path segment is:

\begin{equation}
\Delta\bm{\Sigma}_m
=
\mathbb E[\delta\mathbf{v}_m\,\delta\mathbf{v}_m^{\mathsf{T}}]
\simeq
\sigma_{\theta,m}^{2}
\begin{bmatrix}
1 & L_m & 0 & 0\\
L_m & L_m^2 & 0 & 0\\
0 & 0 & 1 & L_m\\
0 & 0 & L_m & L_m^2
\end{bmatrix}
\end{equation}

For inclined trajectories, the geometric transformation from local scattering to the projected observables in the experimental coordinate system must also be taken into account. For each path segment, two orthogonal directions are defined in the plane perpendicular to the local direction of motion. The local scattering is represented by the two-dimensional angular increment \(\delta\bm{\eta}_{im}=(\delta\eta_{1,im},\delta\eta_{2,im})^{\mathsf{T}}\). A first-order Jacobian maps this increment to its contribution to the four-dimensional angle–displacement observation vector as:

\begin{equation}
\delta\mathbf{v}_{im}
\simeq
\mathbf{J}_{im}\,\delta\bm{\eta}_{im}
\end{equation}

\begin{figure}[htb]
  \centerline{\vbox{\offinterlineskip
    \hbox{\includegraphics[trim=0 17bp 0 0,clip,width=3.5in]{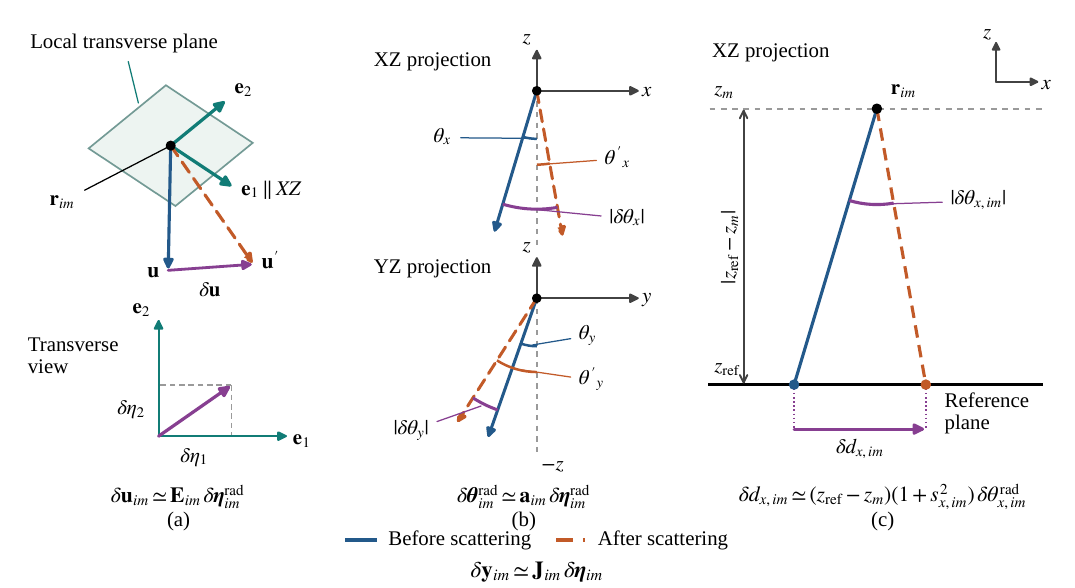}}
    \kern2pt
    \hbox to 3.5in{\hfil\scriptsize\(\delta\mathbf{v}_{im}\simeq\mathbf{J}_{im}\,\delta\bm{\eta}_{im}\)\hfil}
    \kern0pt}} 
  \caption{Geometric calculation of the angle–displacement response Jacobian: (a) local scattering, (b) projected angular increments, and (c) transverse displacement at the reference plane.}
  \label{fig2}
\end{figure}

The geometric calculation of \(\mathbf J_{im}\) is illustrated in \figurename~\ref{fig2}. Let \(s_x\) and \(s_y\) denote the projected trajectory slopes at the segment center, and define \(g_x=\sqrt{1+s_x^2}\), \(g_y=\sqrt{1+s_y^2}\), and \(g=\sqrt{1+s_x^2+s_y^2}\). The local unit direction and two orthogonal transverse basis vectors are given by

\begin{equation}
\begin{aligned}
\mathbf u_{im}
&=-\frac{1}{g}
\begin{bmatrix}s_x\\s_y\\1\end{bmatrix},
\qquad
\mathbf e_{1,im}
=\frac{1}{g_x}
\begin{bmatrix}1\\0\\-s_x\end{bmatrix},\\
\mathbf e_{2,im}
&=\mathbf u_{im}\times\mathbf e_{1,im}.
\end{aligned}
\end{equation}

As shown in \figurename~\ref{fig2}(a), a small angular deflection changes the unit tangent from \(\mathbf{u}_{im}\) to \(\mathbf{u}'_{im}\). Let \(\varepsilon\) denote the angle between these two unit vectors. After scattering, the component of the unit tangent along the original direction of motion changes from \(1\) to \(\cos\varepsilon\), while the magnitude of its projection onto the transverse plane changes from \(0\) to \(\sin\varepsilon\). Under the small-angle approximation, \(\cos\varepsilon-1\simeq-\varepsilon^2/2\) and \(\sin\varepsilon\simeq\varepsilon\). Thus, to first order, the change in the unit tangent is confined to the transverse plane. The components of this change along the two transverse basis vectors are approximately equal to the corresponding local angular increments.

\begin{equation}
\begin{aligned}
\delta\mathbf{u}_{im}
&=\mathbf{u}'_{im}-\mathbf{u}_{im}\\
&\simeq\mathbf{e}_{1,im}\delta\eta_{1,im}
+\mathbf{e}_{2,im}\delta\eta_{2,im}\\
&=\mathbf{E}_{im}\delta\boldsymbol{\eta}_{im}
\label{eq23}
\end{aligned}
\end{equation}

where \(\mathbf{E}_{im}=[\mathbf{e}_{1,im},\mathbf{e}_{2,im}]\) is the \(3\times2\) matrix formed by the two transverse basis vectors.

\figurename~\ref{fig2}(b) illustrates how a change in the unit tangent affects the two projected angles. For a direction vector \(\mathbf u=(u_x,u_y,u_z)^{\mathrm T}\), the slopes in the \(x\)–\(z\) and \(y\)–\(z\) planes are \(u_x/u_z\) and \(u_y/u_z\), respectively. The corresponding projected angles are expressed as

\begin{equation}
\boldsymbol{\theta}(\mathbf u)=
\begin{bmatrix}
\arctan(u_x/u_z)\\
\arctan(u_y/u_z)
\end{bmatrix}
\end{equation}

For small muon deflections within each path segment, the projected angular increments \(\delta\boldsymbol{\theta}_{im}\) can be approximated by a first-order Taylor expansion of \(\boldsymbol{\theta}(\mathbf{u})\) about \(\mathbf{u}_{im}\).

\begin{equation}
\delta\boldsymbol{\theta}_{im}
\simeq
\left.
\frac{\partial\boldsymbol{\theta}}
{\partial\mathbf u}
\right|_{\mathbf u=\mathbf u_{im}}
\delta\mathbf u_{im}
=
\mathbf B_{im}\delta\mathbf u_{im}
\end{equation}

where \(\mathbf B_{im}\) is the \(2\times3\) Jacobian matrix of the projected angles with respect to the components of the unit tangent. 
\begin{equation}
\begin{aligned}
\mathbf B_{im}
&=
\left.
\frac{\partial\boldsymbol\theta}
{\partial\mathbf u}
\right|_{\mathbf u=\mathbf u_{im}}\\[6pt]
&=
\left.
\begin{bmatrix}
\dfrac{u_z}{u_x^2+u_z^2}
&0&
-\dfrac{u_x}{u_x^2+u_z^2}\\[10pt]
0&
\dfrac{u_z}{u_y^2+u_z^2}&
-\dfrac{u_y}{u_y^2+u_z^2}
\end{bmatrix}
\right|_{\mathbf u=\mathbf u_{im}}
\end{aligned}
\end{equation}

With \(\delta\mathbf{u}_{im}\simeq\mathbf{E}_{im}
\delta\boldsymbol{\eta}_{im}\), the two local angular increments can be mapped to the angular increments in the \(x\)--\(z\) and \(y\)--\(z\) projections.

\begin{equation}
\begin{bmatrix}
\delta\theta_{x,im}\\
\delta\theta_{y,im}
\end{bmatrix}
\simeq
\mathbf{a}_{im}
\begin{bmatrix}
\delta\eta_{1,im}\\
\delta\eta_{2,im}
\end{bmatrix}
\end{equation}

where the \(2\times2\) angular response matrix is given by
\begin{equation}
\mathbf{a}_{im}
=\mathbf{B}_{im}\mathbf{E}_{im}
=
\begin{bmatrix}
-\dfrac{g}{g_x} & 0\\[8pt]
-\dfrac{g s_xs_y}{g_xg_y^2} & \dfrac{g^2}{g_xg_y^2}
\end{bmatrix}
\end{equation}

As shown in \figurename~\ref{fig2}(c), the projected angular increment changes the trajectory slope, resulting in a transverse displacement at the reference plane. Since \(s_p=\tan\theta_p\), the displacement contribution is approximated by

\begin{equation}
\delta d_{p,im}
\simeq L_m(1+s_{p,im}^2)\delta\theta_{p,im}
\end{equation}

Combining the angular and displacement responses gives the geometric response Jacobian:

\begin{equation}
\mathbf J_{im}=
\begin{bmatrix}
\mathbf a_{x,im}\\
L_m(1+s_{x,im}^2)\mathbf a_{x,im}\\
\mathbf a_{y,im}\\
L_m(1+s_{y,im}^2)\mathbf a_{y,im}
\end{bmatrix}
\end{equation}

Under the assumption of locally isotropic scattering, the angular increments along the two orthogonal directions have equal variances and zero covariance. With the zero-mean assumption above, their covariance matrix is
\begin{equation}
    \mathbf{Q}_{im}
=
\mathbb E\!\left[
\delta\bm{\eta}_{im}\,
\delta\bm{\eta}_{im}^{\mathsf{T}}
\right]
=
\sigma_{\theta,im}^{2}\mathbf I_2
\end{equation}

where \(\mathbf I_2\) is the \(2\times2\) identity matrix. Let \(\Delta\bm{\Sigma}_{im}\) denote the contribution of the \(m\)-th path segment of event \(i\) to the covariance of the four-dimensional observation vector. Substituting the geometric mapping into the covariance expression yields
\begin{equation}
\begin{aligned}
\Delta\bm{\Sigma}_{im}
&\simeq
\mathbb E\!\left[
(\mathbf{J}_{im}\delta\bm{\eta}_{im})
(\mathbf{J}_{im}\delta\bm{\eta}_{im})^{\mathsf{T}}
\right]\\[4pt]
&=\mathbf{J}_{im}\mathbf{Q}_{im}\mathbf{J}_{im}^{\mathsf{T}}
=\sigma_{\theta,im}^{2}
\mathbf{J}_{im}\mathbf{J}_{im}^{\mathsf{T}}
\end{aligned}
\end{equation}

This expression extends the covariance structure to inclined trajectories and characterizes the fluctuations and correlations among the four observation components. Using the geometric propagation structure derived above, the contribution of the \(m\)th path segment to the scale matrix is defined as:
\begin{equation}
\Delta\mathbf{C}_{im}
=
\rho_{j(i,m)}\,\Delta s_{im}\,
\mathbf{J}_{im}\mathbf{J}_{im}^{\mathsf{T}}
\end{equation}

where \(j(i,m)\) is the index of the voxel to which the segment is assigned and \(\rho_{j(i,m)}\) is the scattering density of that voxel. Considering that the scattering increments from different path segments are uncorrelated, the four-dimensional scale matrix for event \(i\) is obtained by summing the segment contributions along the estimated trajectory and adding the fixed empirical baseline matrix \(\mathbf{N}\):

\begin{equation}
\begin{aligned}
\mathbf{C}_i(\bm{\rho})
&=\mathbf{N}+\sum_m\Delta\mathbf{C}_{im}\\
&=\mathbf{N}+\sum_m\rho_{j(i,m)}\,\Delta s_{im}\,
\mathbf{J}_{im}\mathbf{J}_{im}^{\mathsf{T}}
\end{aligned}
\end{equation}

Here, \(\bm{\rho}=(\rho_1,\ldots,\rho_{M})^{\mathsf{T}}\) is the vector of voxel scattering densities to be reconstructed, with \(M=N_xN_yN_z\). 

The baseline matrix \(\mathbf N=\operatorname{diag}(\mathbf N^{(x)},\mathbf N^{(y)})\) is introduced to account for measurement uncertainties and background scattering. The covariance matrix in each projection is estimated from events near the center of the observation distribution using median absolute deviation (MAD)-based screening. The baseline matrix remains fixed throughout density inversion.
Since muon momenta are not measured event by event in this study, no individual momentum correction is applied. 

\subsection{Scattering Density Reconstruction with a Multivariate Student-\texorpdfstring{\(t\)}{t} Likelihood}
For a given voxel scattering-density field \(\boldsymbol{\rho}\), the event-specific scale matrix \(\mathbf C_i(\boldsymbol{\rho})\) is used to jointly model the scattering angles and transverse displacements in the two projection planes. The likelihood combines the observations from all events to compare how well different density fields fit the measured data. The voxel scattering densities are estimated by minimizing the sum of the negative log-likelihood and a regularization term, subject to a nonnegativity constraint.

\begin{figure}[htb]
  \centerline{\includegraphics[width=3.5in]{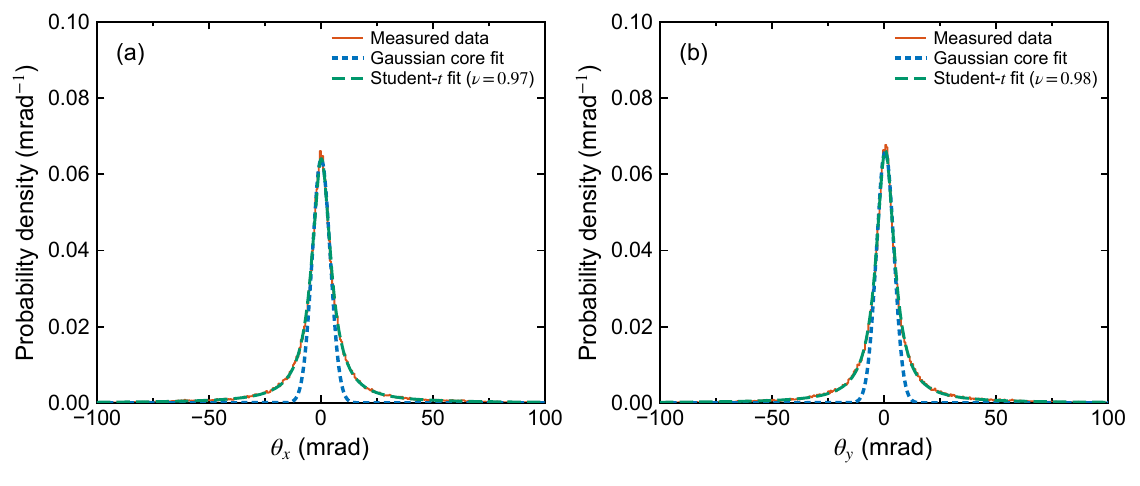}} 
  \caption{Measured projected scattering-angle distributions for a 40 mm-thick lead-tungsten sample in (a) the XZ and (b) the YZ projection. }
  \label{fig3}
\end{figure}

The central region of the projected scattering-angle distribution can generally be approximated by a Gaussian. \figurename~\ref{fig3} shows the measured scattering-angle distributions for a 40-mm-thick lead--tungsten sample in both projections, together with Gaussian core fits and univariate Student-\(t\) fits. The Gaussian fits describe the central regions well but underestimate the measured tail probabilities. The Student-\(t\) fits better describe the overall distributions, although discrepancies remain in the far tails.

For a scalar observation \(r\), the probability density function of the Student-\(t\) distribution with zero location, scale parameter \(s_{\mathrm t}>0\), and degrees of freedom \(\nu>0\) is given by

\begin{equation}
f_{\mathrm t}(r)=
\frac{\Gamma((\nu+1)/2)}
{\Gamma(\nu/2)\sqrt{\nu\pi}\,s_{\mathrm t}}
\left(1+\frac{r^2}{\nu s_{\mathrm t}^2}\right)^{-(\nu+1)/2}
\end{equation}

\begin{figure}[htb]
  \centerline{\includegraphics[width=3.5in]{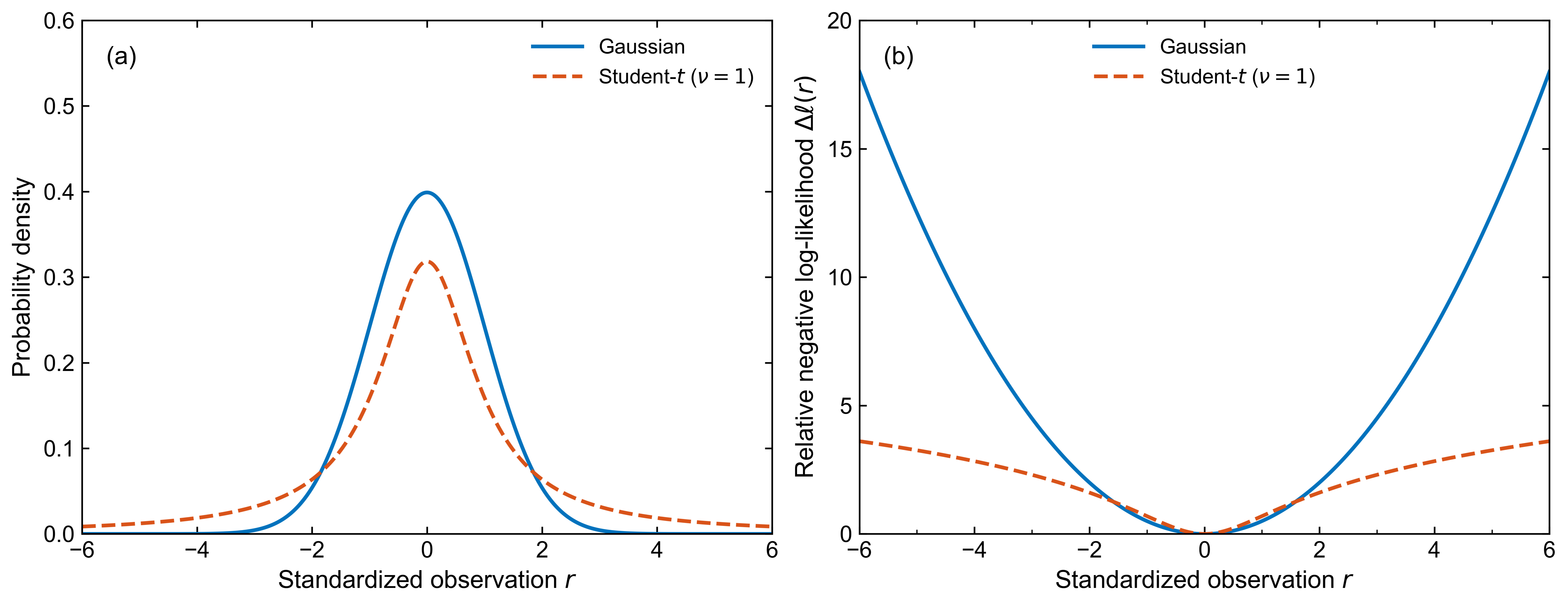}} 
  \caption{Comparison of Gaussian and Student-\(t\) distributions. (a) Probability density. (b) Relative negative log-likelihood. Both distributions are centered at zero, and the parameter values are chosen for illustration.}
  \label{fig4}
\end{figure}

Here, \(\Gamma\) denotes the gamma function. Smaller values of \(\nu\) give heavier tails, and the distribution approaches a Gaussian with variance \(s_{\mathrm t}^2\) as \(\nu\to\infty\). \figurename~\ref{fig4}(a) compares the densities of a standard Gaussian and a unit-scale Student-\(t\) distribution with \(\nu=1\). \figurename~\ref{fig4}(b) shows the relative negative log-likelihood, \(\Delta\ell(r)=-\log f(r)+\log f(0)\). At large \(|r|\), this penalty grows logarithmically with \(r^2\) for the Student-\(t\) model and linearly with \(r^2\) for the Gaussian model. The more slowly growing penalty reduces the influence of large deviations.

To account for both the observed heavy tails and the correlations between scattering angles and transverse displacements, these observables are jointly modeled using a four-dimensional Student-\(t\) distribution~\cite{bib27}. Given the voxel scattering-density vector \(\boldsymbol{\rho}\), the conditional probability density of the observation vector \(\mathbf{v}_i\) for the \(i\)th muon event is given by

\begin{equation}
f(\mathbf{v}_i\mid\bm\rho)=
\frac{\Gamma((\nu+4)/2)}
{\Gamma(\nu/2)(\nu\pi)^2
|\mathbf C_i(\bm\rho)|^{1/2}}
\left(1+\frac{\mathcal{D}_i^2}{\nu}\right)^{-(\nu+4)/2}
\end{equation}

where \(\mathcal{D}_i^2=\mathbf{v}_i^{\mathsf T}\mathbf C_i(\bm\rho)^{-1}\mathbf{v}_i\) is the squared Mahalanobis distance, which quantifies the joint deviation of the four-dimensional observation vector from the distribution center with respect to the scale matrix.

With the degrees of freedom \(\nu\) fixed during density inversion, the negative log-likelihood for the \(i\)-th muon event, omitting terms independent of \(\bm\rho\), is given by

\begin{equation}
\mathcal L_i(\bm\rho)
=
\frac{1}{2}\log|\mathbf C_i(\bm\rho)|
+
\frac{\nu+4}{2}
\log\left(1+\frac{\mathcal{D}_i^2}{\nu}\right)
\end{equation}

The first term accounts for the normalization of the probability density and prevents excessive expansion of the scale matrix, while the second term penalizes the joint deviation of the four observation components. Compared with the Gaussian likelihood, the second term grows more slowly for large \(\mathcal{D}_i^2\), thereby reducing the influence of events with large joint deviations on scattering-density estimation.

To stabilize reconstruction with limited track statistics, spatial regularization and a quadratic amplitude penalty are added to the average negative log-likelihood to constrain neighboring density differences and density magnitudes, respectively. Using the scaled variables \(w_j=\rho_j/\rho_*\), with a fixed \(\rho_*>0\), the regularized optimization problem for \(n\) muon events and \(M=N_xN_yN_z\) voxels is given by:
\begin{equation}
\begin{aligned}
\hat{\mathbf w}
&=\underset{0\leq w_j\leq w_{\max}}{\arg\min}
\biggl\{
\frac{1}{n}\sum_{i=1}^{n}\mathcal L_i(\rho_*\mathbf w)
+\alpha R(\mathbf w)
+\frac{\beta}{2M}\sum_{j=1}^{M}w_j^2
\biggr\},\\
\hat{\bm\rho}&=\rho_*\hat{\mathbf w},
\qquad w_{\max}=\frac{\rho_{\max}}{\rho_*}
\end{aligned}
\end{equation}

The parameters \(\alpha\) and \(\beta\) control the strengths of spatial regularization and the amplitude penalty, respectively, and \(\rho_{\mathrm{max}}\) is a prescribed density upper bound. 

Spatial regularization based on differences between neighboring image elements has been widely used in statistical image reconstruction~\cite{bib28}. In MuTEA-JAD, the spatial regularization term \(R(\mathbf w)\) is expressed as

\begin{equation}
R(\mathbf w)=
\frac{1}{3}
\sum_{a\in\{x,y,z\}}
\frac{\omega_a}{|\mathcal E_a|}
\sum_{(j,k)\in\mathcal E_a}
\phi_\delta(w_k-w_j)
\end{equation}

where \(\mathcal E_a\) denotes the set of neighboring voxel pairs along direction \(a\), and \(\omega_a\) is the corresponding directional weight, with \(\omega_x=\omega_y=1\). To suppress local density fluctuations while avoiding excessive smoothing in regions with abrupt density changes, the Huber penalty function is adopted:

\begin{equation}
\phi_\delta(\xi)=
\begin{cases}
\dfrac{\xi^2}{2}, & |\xi|\leq\delta,\\[6pt]
\delta\left(|\xi|-\dfrac{\delta}{2}\right),
& |\xi|>\delta
\end{cases}
\end{equation}

where \(\xi=w_k-w_j\), and \(\delta\) is the threshold separating the quadratic and linear regimes. Compared with the conventional quadratic penalty, the Huber penalty imposes a weaker penalty on larger density differences, thereby reducing excessive smoothing at material boundaries.

The quadratic amplitude penalty is the mean of the squared voxel densities and constitutes Ridge-type regularization, which constrains parameter magnitudes and reduces estimation instability~\cite{bib29}. The strengths of the spatial and amplitude penalties balance reconstruction stability against structural contrast, as excessive regularization may blur boundaries or underestimate densities.

The voxel densities are iteratively estimated from a uniform initial guess using L-BFGS-B with analytical gradients.

\section{System Setup}

\subsection{MST Prototype System}
The MST system~\cite{bib30} developed in our laboratory comprises six Micromegas detector layers arranged in upstream and downstream tracking modules. Each detector provides two-dimensional position measurements in the X and Y directions over a sensitive area of $\SI{600}{\milli\metre}\times\SI{600}{\milli\metre}$. Each tracking module contains three layers with a nominal interlayer spacing of \SI{150}{\milli\metre}. The nominal gap between the two innermost layers is \SI{600}{\milli\metre}, defining the region available for placing the imaging objects. 

Detector signals are read out by front-end cards~\cite{bib31} based on the STAGE~\cite{bib32} application-specific integrated circuit and transferred through a data acquisition (DAQ) board~\cite{bib33} to a host computer. The system operates in self-trigger mode: layer-level pre-trigger signals are sent to the DAQ, which generates a global trigger when the upstream and downstream tracking modules satisfy the coincidence condition.

The spatial resolution of a single Micromegas layer is approximately \SI{0.35}{\milli\metre}, and the angular resolution of a three-layer tracking module is approximately \SI{2}{\milli\radian}~\cite{bib34}. The two-dimensional reconstruction efficiency exceeds \SI{95}{\percent}. 

\subsection{Simulation Setup}
\begin{figure}[htb]
  \centerline{\includegraphics[width=3.5in]{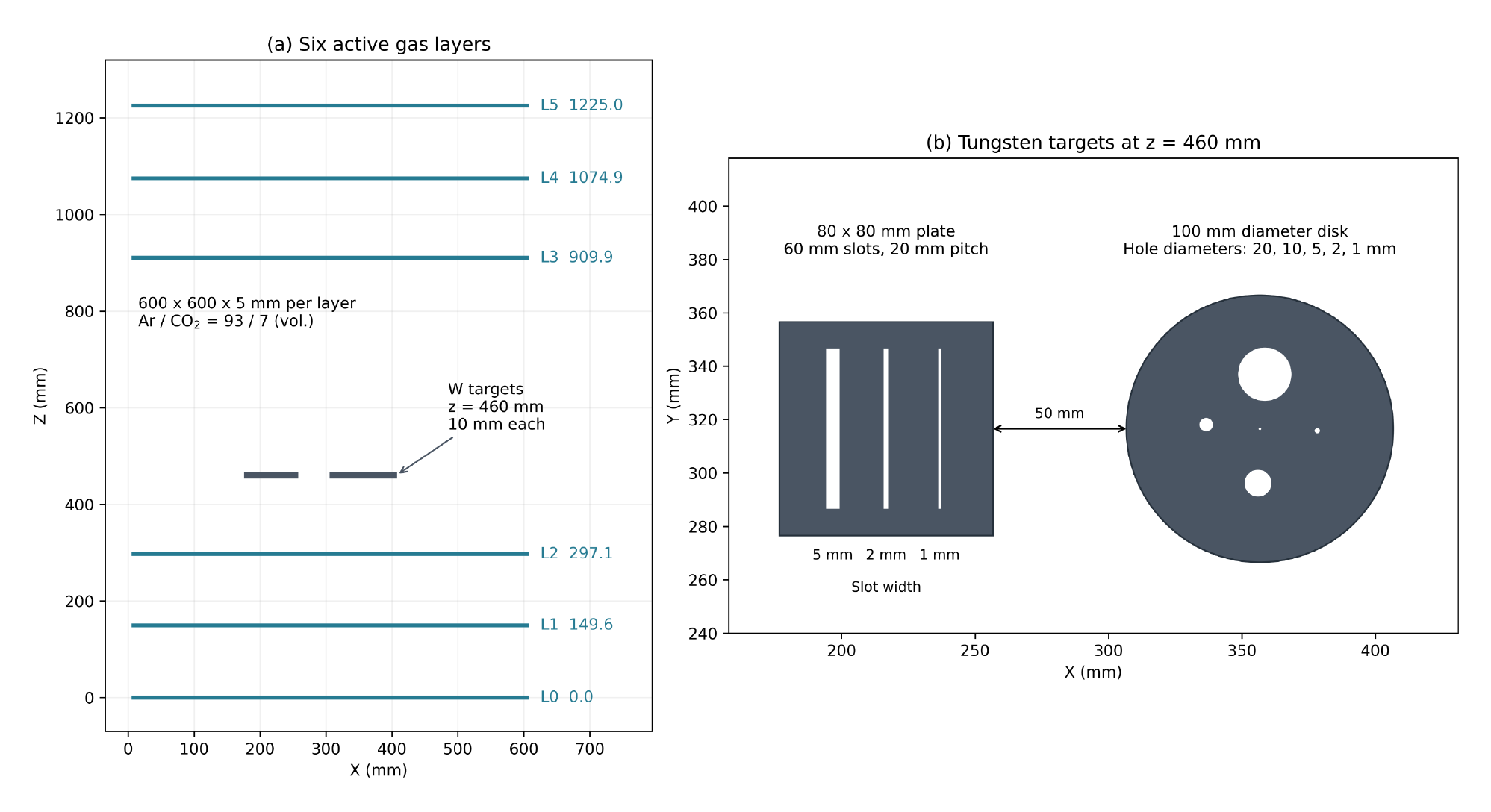}} 
  \caption{Simulated detector layout and tungsten target geometry. (a) Detector layers and target positions. (b) Dimensions of the tungsten targets, holes, and slits.}
  \label{fig5}
\end{figure}

To evaluate MuTEA-JAD, muon scattering simulations were performed using Geant4 11.4.2~\cite{bib35} with the QGSP\_BERT reference physics list. The simulated detector geometry followed the dimensions and layer arrangement of the MST prototype, as shown in \figurename~\ref{fig5}(a).

The targets in \figurename~\ref{fig5}(b) were a slotted tungsten plate and a perforated tungsten disk, both \SI{10}{\milli\metre} thick and positioned at \(z=\SI{460}{\milli\metre}\). The \(\SI{80}{\milli\metre}\times\SI{80}{\milli\metre}\) plate had three
\SI{60}{\milli\metre}-long slits, with widths of 5, 2, and \SI{1}{\milli\metre} and a center-to-center spacing of \SI{20}{\milli\metre}.
The \SI{100}{\milli\metre}-diameter disk had five circular holes with diameters of 20, 10, 5, 2, and \SI{1}{\milli\metre}.
The targets were simulated with and without stainless steel shielding. In the shielded configuration, a \(\SI{400}{\milli\metre}\times\SI{400}{\milli\metre}\times\SI{5}{\milli\metre}\) stainless steel plate was placed against each of the upper and lower surfaces of the targets.

Cosmic-ray muons were generated with EcoMug v1.3~\cite{bib36} on a \(\SI{1000}{\milli\metre}\times\SI{1000}{\milli\metre}\) plane located \SI{100}{\milli\metre} above the midplane of the uppermost sensitive gas layer. To model the detector's spatial resolution, independent zero-mean Gaussian errors with a standard deviation of \SI{350}{\micro\metre} were added to the \(X\) and \(Y\) hit coordinates in each layer before track reconstruction.

\subsection{Experimental Samples and Image Quality Assessment}
Following the simulations, imaging experiments were conducted using the MST prototype system to evaluate MuTEA-JAD under experimental conditions. Four sample types with different material compositions and geometries were selected and are described below.

\begin{figure}[htb]
  \centerline{\includegraphics[width=3.5in]{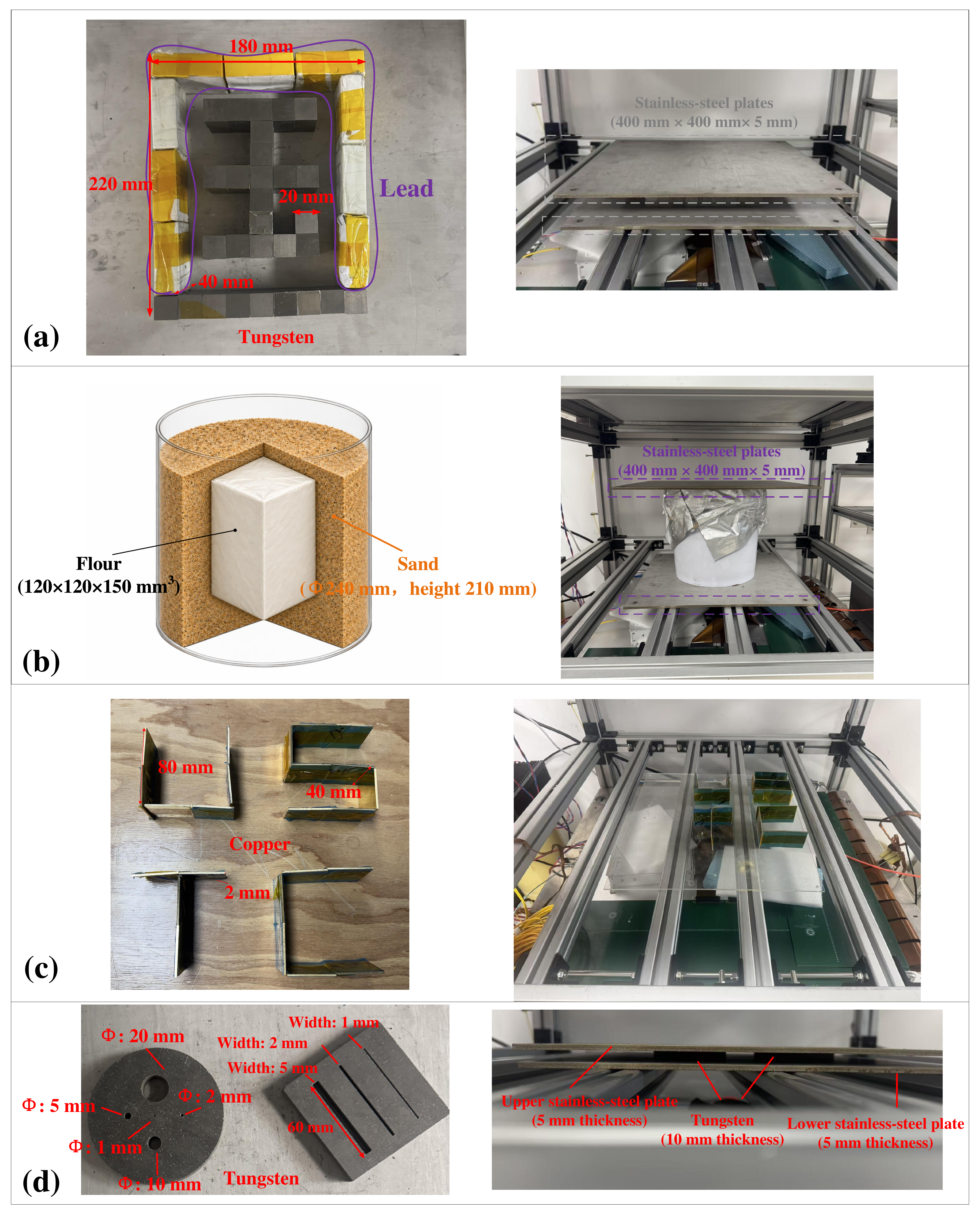}} 
  \caption{Test samples and experimental arrangements.(a) Lead–tungsten “guo” sample. (b) Flour embedded in sand. (c) Copper strips forming the letters “USTC.” (d) Perforated tungsten disk and slotted tungsten plate. The stainless steel plates used for shielding are shown in (a), (b), and (d).}
  \label{fig6}
\end{figure}

\begin{itemize}
    \item \textbf{Lead–tungsten ``guo'' sample} (\figurename~\ref{fig6}(a)).
   Lead and tungsten cubes with an edge length of \SI{20}{\milli\metre} were arranged to form the Chinese character ``guo.'' The sample measured \(\SI{180}{\milli\metre} \times \SI{220}{\milli\metre}\) in the \(xy\) plane and was \SI{40}{\milli\metre} thick along the \(z\)-axis. For the shielded measurements, a
    \SI{5}{\milli\metre}-thick stainless steel plate covered each of
    the upper and lower faces.

    \item \textbf{Flour-and-sand sample} (\figurename~\ref{fig6}(b)).
     A flour block measuring \(\SI{120}{\milli\metre} \times \SI{120}{\milli\metre} \times \SI{150}{\milli\metre}\) was embedded in sand inside a cylindrical container \SI{240}{\milli\metre} in diameter and \SI{210}{\milli\metre} high. For the shielded measurements, a
    \SI{5}{\milli\metre}-thick stainless steel plate covered each of
    the upper and lower faces.

    \item \textbf{Unshielded copper-strip ``USTC'' sample} (\figurename~\ref{fig6}(c)).

    The letters were formed from copper strips \SI{2}{\milli\metre}
    wide, \SI{40}{\milli\metre} long, and \SI{40}{\milli\metre} thick
    along \(z\).

    \item \textbf{Tungsten disk and square plate} (\figurename~\ref{fig6}(d)).
    Both samples were \SI{10}{\milli\metre} thick. The disk had five
    circular holes with diameters of 1, 2, 5, 10, and \SI{20}{\milli\metre}.
    The plate had three \SI{60}{\milli\metre}-long slits with widths of
    1, 2, and \SI{5}{\milli\metre}. Both samples were imaged with and
    without shielding. For the shielded measurements, a
    \SI{5}{\milli\metre}-thick stainless steel plate covered each of
    the upper and lower faces.
\end{itemize}

The contrast-to-noise ratio (CNR) is used to quantitatively evaluate reconstruction quality. It measures the distinguishability of two regions by comparing the difference between their mean reconstructed values with the fluctuations within each region:

\begin{equation}
\mathrm{CNR}_{\mathrm A,\mathrm B}
=
\frac{|\mu_{\mathrm A}-\mu_{\mathrm B}|}
{\sqrt{\sigma_{\mathrm A}^2+\sigma_{\mathrm B}^2}}
\end{equation}

Here, \(\mu_{\mathrm A}\) and \(\mu_{\mathrm B}\) are the mean reconstructed values in the two regions of interest, and \(\sigma_{\mathrm A}\) and \(\sigma_{\mathrm B}\) are their respective standard deviations. A higher CNR indicates a larger difference in regional means relative to the fluctuations within the regions, making the two regions easier to distinguish.

\section{Simulation Results}
\label{sec:imaging_result}

For each track count and shielding condition, PoCA, MuTEA-PoCA, and MuTEA-JAD reconstructed the tungsten samples from the same simulated
tracks. The MuTEA-JAD settings in Table~\ref{tab:simulation_parameters} were fixed within each run. The images show the reconstructed scattering density averaged along \(z\) from \SI{455}{\milli\metre} to \SI{465}{\milli\metre}, with \(x\) and \(y\) each spanning
\SI{100}{\milli\metre} to \SI{500}{\milli\metre}.

\begin{table}[htbp]
\centering
\caption{MuTEA-JAD settings for tungsten samples.}
\label{tab:simulation_parameters}
\small
\setlength{\tabcolsep}{3pt}

\begin{tabularx}{\columnwidth}{@{}Xl@{}}
\toprule
Parameter & Setting \\
\midrule
Voxel grid $(N_x,N_y,N_z)$       & $200\times200\times200$ \\
Voxel size $(h_x,h_y,h_z)$       & $(2,2,3.1)$\,mm \\
Degrees of freedom $\nu$        & $4$ \\
Spatial regularization          & Huber-TV ($\delta=0.6$) \\
Reg. strength $\alpha$ (no steel)   & $(0.8,0.4,0.3)$ \\
Reg. strength $\alpha$ (with steel) & $(0.6,0.4,0.3)$ \\
Amplitude penalty $\beta$       & $10^{-4}$ \\
Density scale $\rho_*$           & $0.05$\,mrad$^2$/mm \\
\bottomrule
\end{tabularx}

\smallskip
\begin{minipage}{\columnwidth}
\footnotesize
The $\alpha$ values are listed in order of increasing track count:
$(1.5,3.0,4.5)\times10^5$.
\end{minipage}
\end{table}

\begin{figure}[htb]
  \centerline{\includegraphics[width=3.5in]{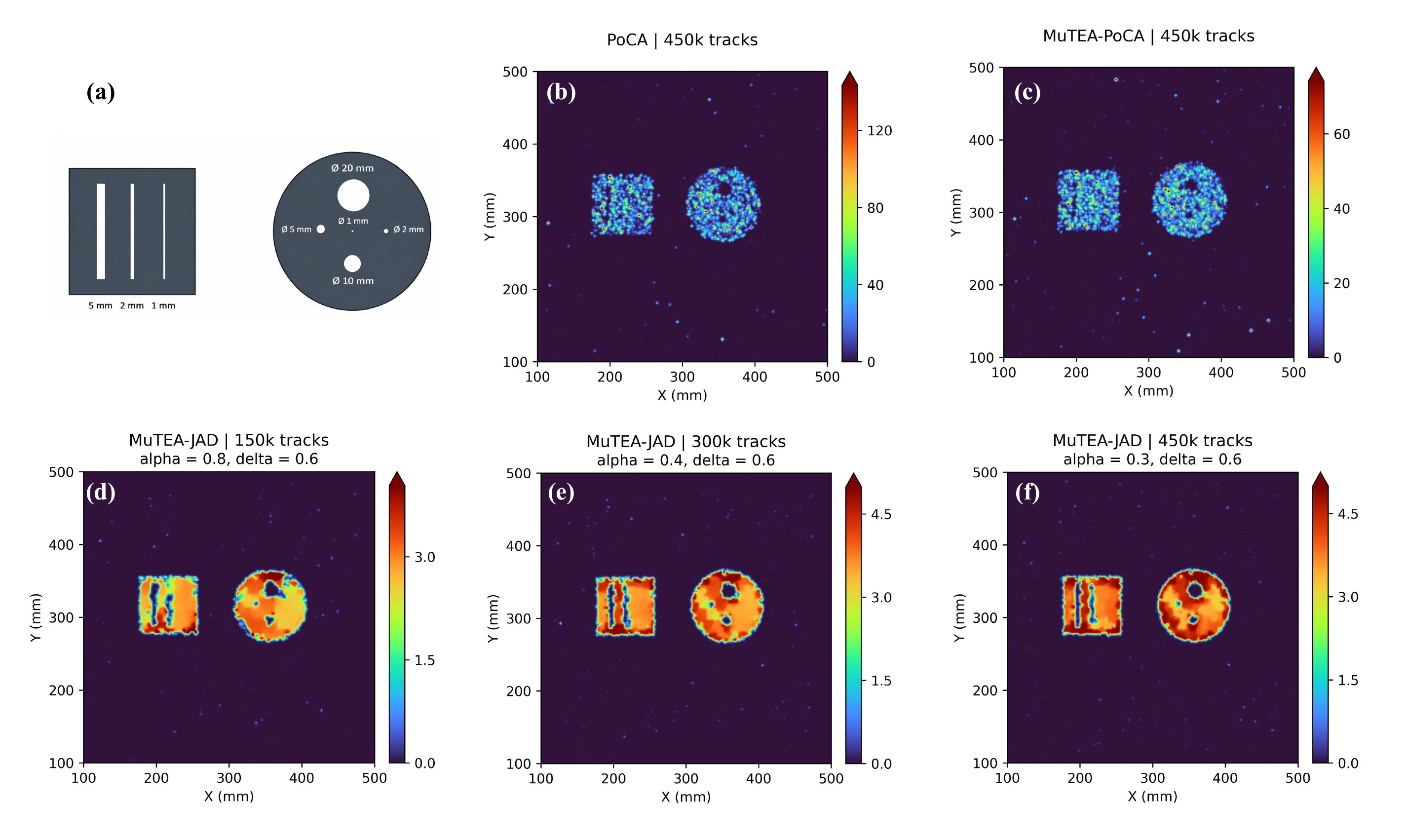}} 
  \caption{Simulated reconstructions of tungsten samples with holes and slits without stainless steel shielding. (a) Sample geometry; (b, c) PoCA and MuTEA-PoCA using \(4.5\times10^5\) tracks; (d–f) MuTEA-JAD using \(1.5\times10^5\), \(3.0\times10^5\), and \(4.5\times10^5\) tracks, respectively.}
  \label{fig7}
\end{figure}

Without stainless steel shielding, MuTEA-JAD recovers the overall sample contours at all three track counts. At \(1.5\times10^5\) tracks, \figurename~\ref{fig7}(d) shows three identifiable holes (20, 10, and \SI{5}{\milli\metre} in diameter) and the \SI{5}{\milli\metre}-wide slit. At \(3.0\times10^5\) and \(4.5\times10^5\) tracks, the hole boundaries become clearer, and the low-scattering-density region corresponding to the \SI{2}{\milli\metre}-wide slit becomes more distinct and continuous, as shown in \figurename~\ref{fig7}(e) and (f). PoCA and MuTEA-PoCA distinguish only the two largest holes and the widest slit, with more
scattered responses and less continuous boundaries than MuTEA-JAD. The \SI{1}{\milli\metre}-wide slit and the two smallest holes remain
indistinct with all three methods.

\begin{figure}[htb]
  \centerline{\includegraphics[width=3.5in]{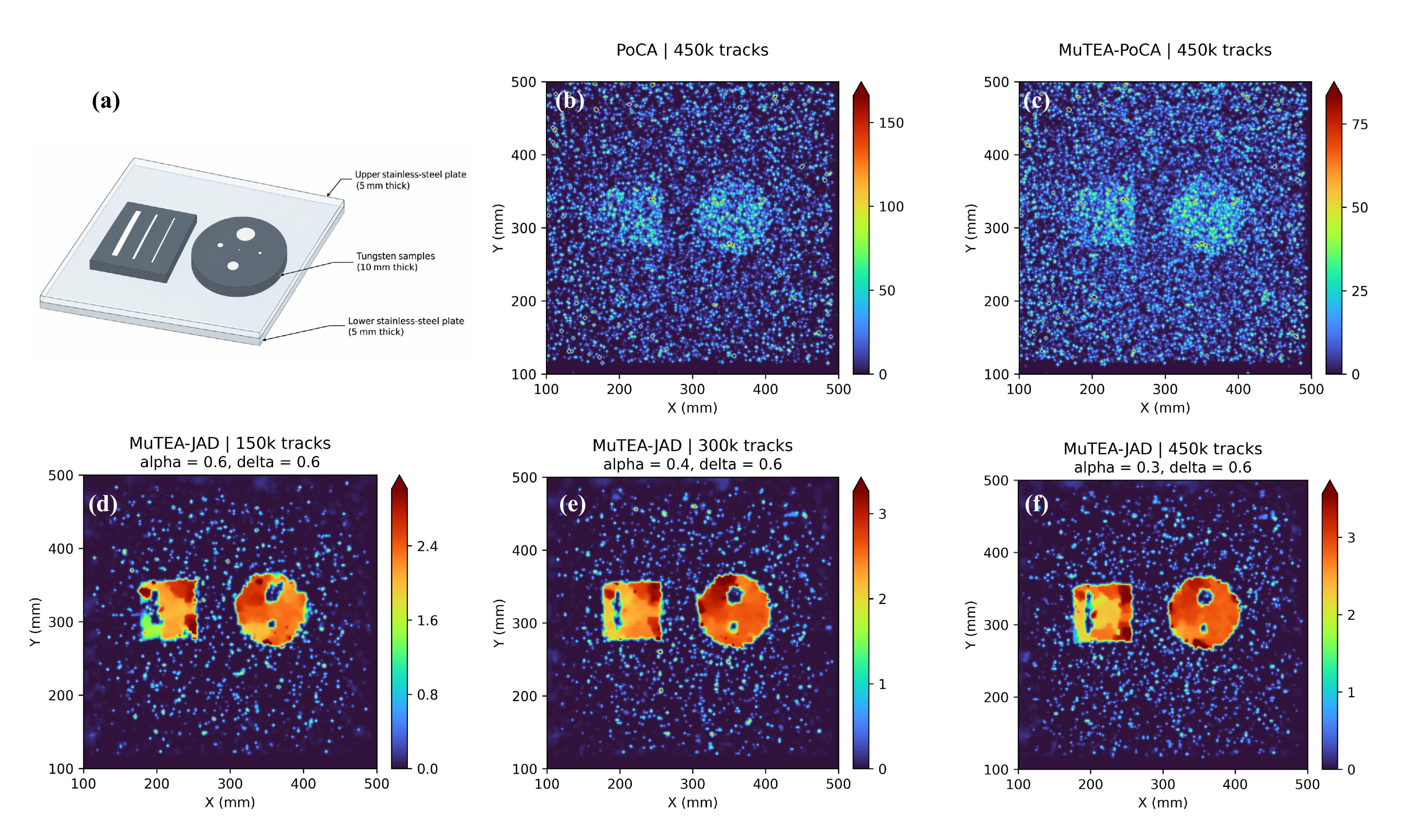}} 
  \caption{Simulated reconstructions of tungsten samples with holes and slits with stainless steel shielding. (a) Sample geometry; (b, c) PoCA and MuTEA-PoCA using \(4.5\times10^5\) tracks; (d–f) MuTEA-JAD using \(1.5\times10^5\), \(3.0\times10^5\), and \(4.5\times10^5\) tracks, respectively. }
  \label{fig8}
\end{figure}

\figurename~\ref{fig8} shows the reconstructions with a \SI{5}{\milli\metre}-thick stainless steel plate above and below the samples. The plates increase background responses and reduce the visibility of fine structures in all three methods. Using \(1.5\times10^5\) tracks, MuTEA-JAD recovers both sample contours and clearly reveals the \SI{20}{\milli\metre}-diameter hole. Low-scattering-density regions corresponding to the \SI{10}{\milli\metre}-diameter hole and the \SI{5}{\milli\metre}-wide slit are also visible, although the slit is discontinuous, as shown in \figurename~\ref{fig8}(d). With \(3.0\times10^5\) and \(4.5\times10^5\) tracks, localized low-scattering-density regions also appear at the \SI{2}{\milli\metre}-wide slit, but its full structure and smaller features remain unresolved, as shown in Figs.~\ref{fig8}(e) and~\ref{fig8}(f). In comparison, PoCA and MuTEA-PoCA show only approximate sample outlines amid scattered background responses even with \(4.5\times10^5\) tracks, as shown in Figs.~\ref{fig8}(b) and~\ref{fig8}(c).

\section{Experimental Results}

For all experimental datasets, MuTEA-JAD employed a four-dimensional Student-\(t\) likelihood with \(\nu=4\) and Huber spatial regularization. The amplitude penalty coefficient and density scaling factor were fixed at \(\beta=10^{-4}\) and \(\rho_*=\SI{0.05}{\milli\radian\squared\per\milli\metre}\), respectively. To account for differences in voxel size, material response and track statistics, the spatial regularization strength \(\alpha\) and Huber threshold \(\delta\) were selected for each experimental configuration through a limited number of trial reconstructions, considering background fluctuations and the preservation of material boundaries, holes and character strokes. The voxel grids, voxel sizes, spatial regularization strengths, and Huber thresholds for the different samples are summarized in Table~\ref{tab:experimental_parameters}. Each reconstruction used fixed regularization parameters throughout density inversion.

\begin{table}[htbp]
\centering
\caption{MuTEA-JAD reconstruction settings for the experimental samples.}
\label{tab:experimental_parameters}
\footnotesize
\setlength{\tabcolsep}{2.5pt}

\begin{tabularx}{\columnwidth}{@{}Xcccc@{}}
\toprule
Sample & Grid & \shortstack{Voxel size\\(mm)} 
& $\alpha$ & $\delta$ \\
\midrule

``Guo'' Pb--W
& $120^3$ & $(5.1,5.1,5.1)$ & 0.48 & 0.48 \\

Flour in sand
& $35^3$ & $(17.5,17.5,17.5)$ & 0.3 & 1 \\

``USTC'' Cu strips
& $120^3$ & $(5.1,5.1,5.1)$ & 0.48 & 1 \\

W holes/slits (24 h)
& $200^3$ & $(2.0,2.0,3.1)$ & 1 & 0.6 \\

W holes/slits (48, 72 h)
& $200^3$ & $(2.0,2.0,3.1)$ & 0.6 & 0.6 \\

\bottomrule
\end{tabularx}
\end{table}

\subsection{Results of a Lead–Tungsten “guo” Sample under Stainless Steel Shielding}

\begin{figure}[htb]
  \centerline{\includegraphics[width=3in]{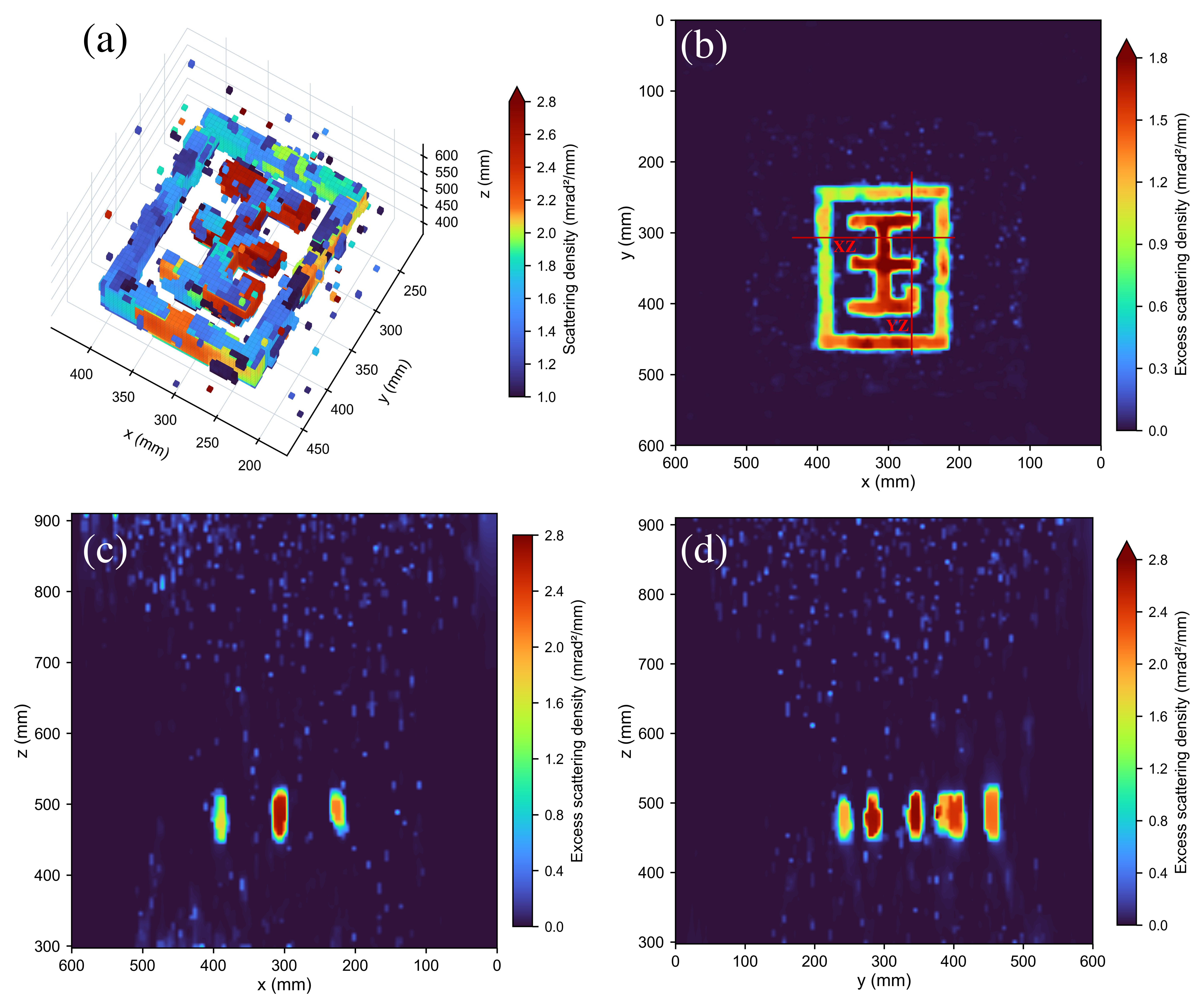}} 
  \caption{MuTEA-JAD reconstruction of the lead–tungsten “guo” target. (a) Thresholded 3D scattering-density map. (b) XY cross-section. (c) XZ cross-section. (d) YZ cross-section. The XZ and YZ sections are extracted along the lines marked in (b).}
  \label{fig9}
\end{figure}

After \SI{24}{\hour} of data acquisition, 149716 valid muon events were obtained for reconstruction. \figurename~\ref{fig9} shows the MuTEA-JAD reconstruction of the lead--tungsten ``Guo'' target. The outer frame, internal bars, and short lower-right segment are discernible, with clear gaps between adjacent features. The tungsten regions generally exhibit higher reconstructed scattering densities than the lead regions. The XZ and YZ cross-sections resolve three and five distinct regions, respectively, consistent with the target geometry.

\begin{figure}[htb]
  \centerline{\includegraphics[width=3.5in]{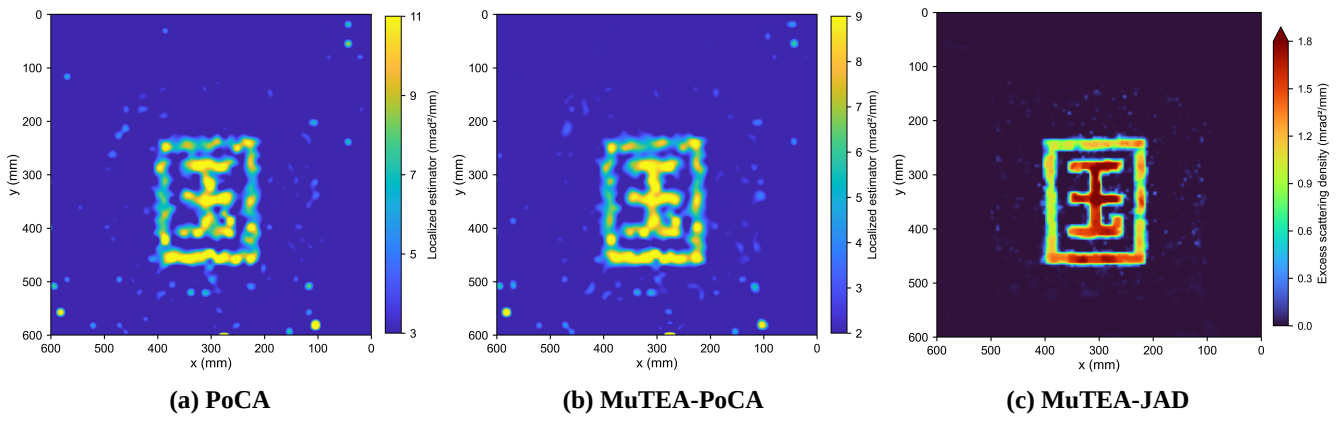}} 
  \caption{XY cross-sections of the lead–tungsten “guo” target reconstructed using (a) PoCA, (b) MuTEA-PoCA, and (c) MuTEA-JAD.}
  \label{fig10}
\end{figure}

\figurename~\ref{fig10} compares the XY reconstructions from the three methods. PoCA produces blurred frame and stroke boundaries, while MuTEA-PoCA improves structural continuity. MuTEA-JAD provides clearer boundaries and gaps between strokes, with fewer background artifacts.

\begin{figure}[htb]
  \centerline{\includegraphics[width=3in]{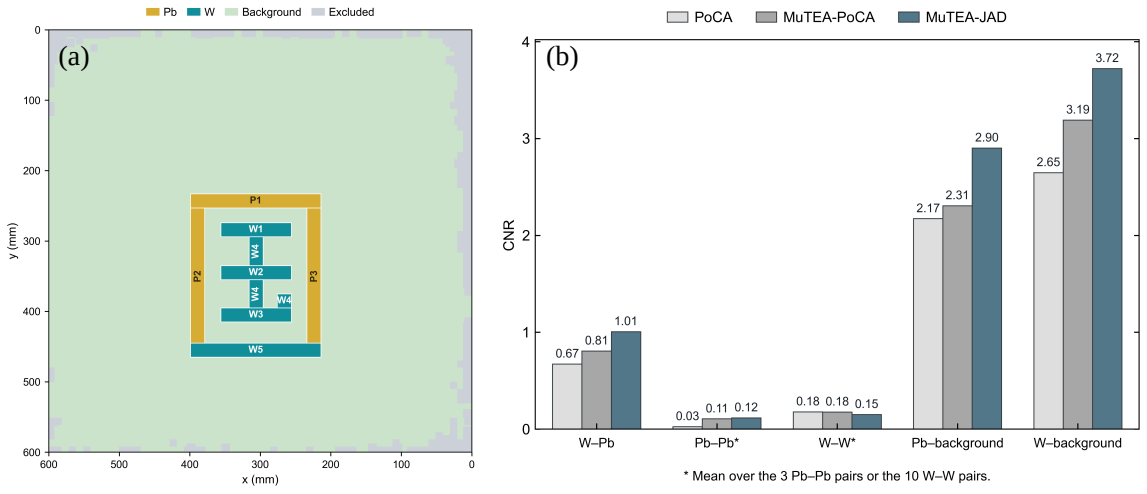}} 
  \caption{CNR evaluation of the lead–tungsten “Guo” sample. (a) ROI definitions. (b) CNR comparison of the three methods.}
  \label{fig11}
\end{figure}

\figurename~\ref{fig11}(a) shows the ROIs encompassing each material and the background region used for CNR evaluation. Material–material and material–background CNRs were calculated from area-weighted means and spatial standard deviations. To evaluate the consistency of reconstructed responses within each material, the CNRs between all pairs of regions of the same material were calculated and averaged, with 3 Pb–Pb pairs and 10 W–W pairs.

As shown in \figurename~\ref{fig11}(b), MuTEA-JAD achieved the highest W–Pb, Pb–background, and W–background CNRs of 1.01, 2.90, and 3.72, respectively. Its mean Pb–Pb and W–W CNRs were 0.12 and 0.15, indicating relatively small response differences within each material alongside improved separation between materials and background.

\subsection{Reconstruction of the Flour Block Embedded in Sand}

\begin{figure}[htb]
  \centerline{\includegraphics[width=3in]{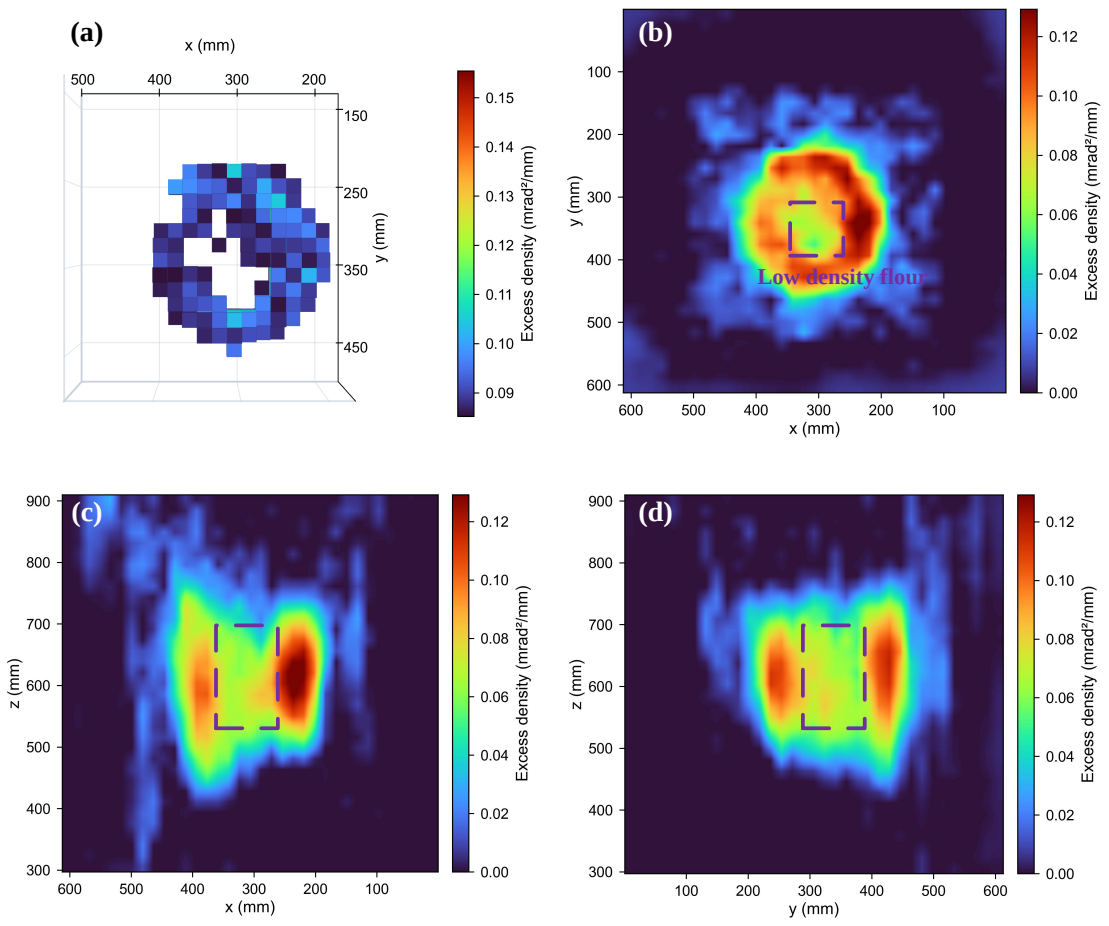}} 
  \caption{MuTEA-JAD reconstruction of the flour block embedded in sand with stainless-steel shielding. (a) Thresholded 3D scattering-density map. (b) XY cross-section through the center of the object. (c) XZ cross-section. (d) YZ cross-section.}
  \label{fig13}
\end{figure}

After \(\SI{24}{\hour}\) of data acquisition, 163816 valid muon events were obtained for reconstruction. \figurename~\ref{fig13} shows the MuTEA-JAD reconstruction of the flour block embedded in sand under stainless steel shielding. In the three-dimensional view in \figurename~\ref{fig13}(a), voxels above the display threshold are predominantly distributed around the periphery of the sample. The XY cross-section in \figurename~\ref{fig13}(b) exhibits a central region of lower scattering density surrounded by a ring of higher scattering density. In the XZ and YZ cross-sections shown in \figurename~\ref{fig13}(c) and (d), respectively, two regions of higher scattering density are observed on either side of the central low-scattering region. The scattering-density contrast in all three orthogonal cross-sections allows the flour block to be distinguished from the surrounding sand.

\begin{figure}[htb]
  \centerline{\includegraphics[width=3.5in]{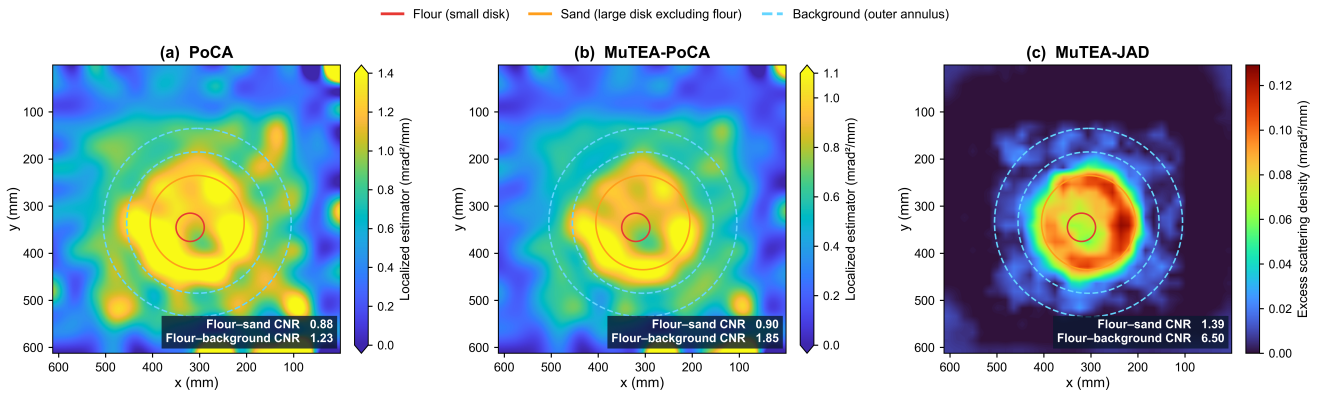}} 
  \caption{XY cross-sections of the flour block embedded in sand reconstructed using (a) PoCA, (b) MuTEA-PoCA, and (c) MuTEA-JAD.}
  \label{fig14}
\end{figure}

\figurename~\ref{fig14} compares the XY cross-sections reconstructed using the three methods. Both PoCA and MuTEA-PoCA reveal a region of lower scattering response near the sample center. However, the outer contours remain blurred, and noticeable background artifacts are present. For the marked ROIs, the flour–sand CNRs are 0.88, 0.90, and 1.39 for PoCA, MuTEA-PoCA, and MuTEA-JAD, respectively. The corresponding flour–background CNRs are 1.23, 1.85, and 6.50.  These results indicate improved separation of the flour region from both the surrounding sand and the background. 

\subsection{``USTC" Letters Composed of \SI{2}{\milli\metre}-Wide Copper Strips}

\begin{figure}[htb]
  \centerline{\includegraphics[width=3.5in]{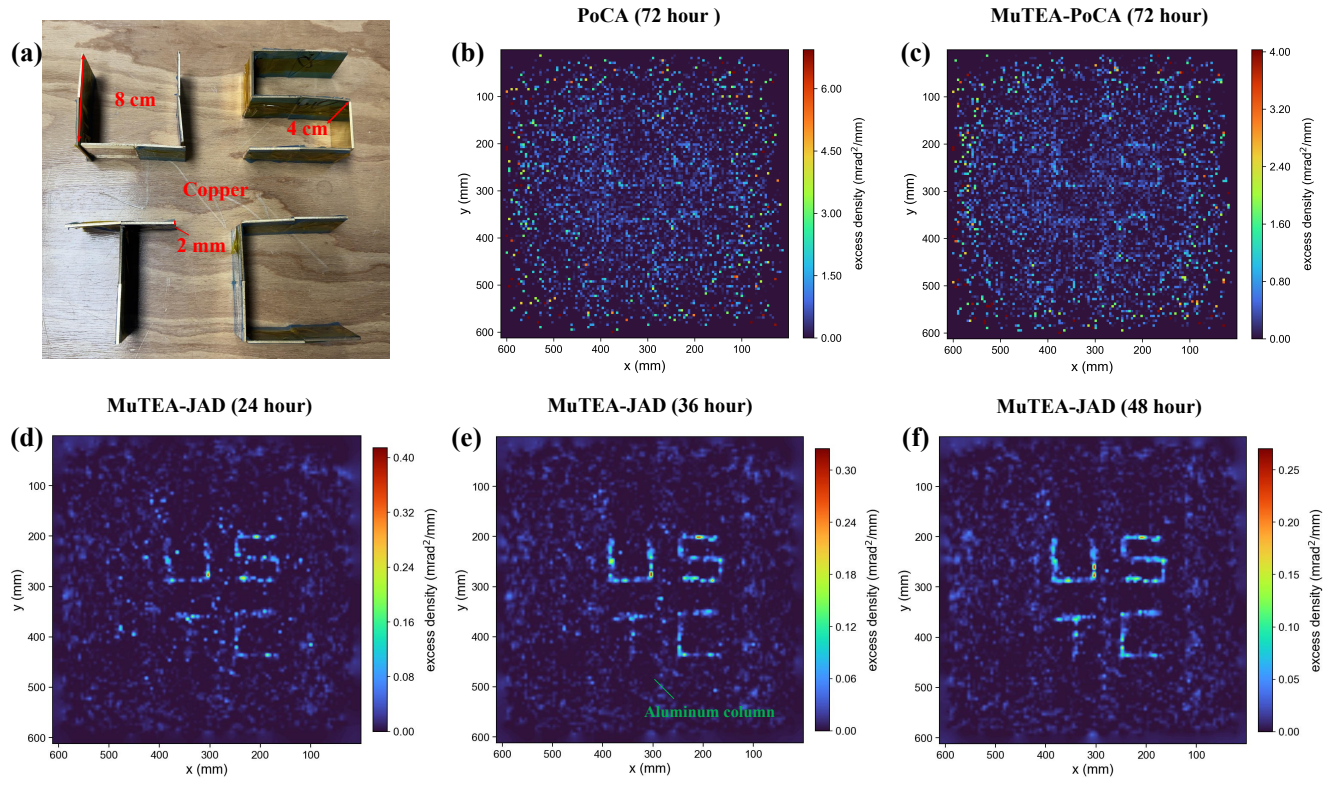}} 
  \caption{Reconstruction of the “USTC” copper-strip. (a) Sample photograph. (b) PoCA, \SI{72}{\hour}. (c) MuTEA-PoCA, \SI{72}{\hour}. (d–f) MuTEA-JAD, \SI{24}{\hour}, \SI{36}{\hour}, and \SI{48}{\hour}, respectively. All images show the reconstructed density averaged along \(z\) over \(\SI{450}{\milli\metre}\text{--}\SI{500}{\milli\metre}\). }
  \label{fig15}
\end{figure}

After \SI{24}{\hour}, \SI{36}{\hour}, and \SI{48}{\hour} of data acquisition, 136906, 204655, and 271890 valid muon events were obtained, respectively. \figurename~\ref{fig15} presents the experimental arrangement and reconstruction results of the ``USTC'' target composed of \SI{2}{\milli\metre}-wide copper strips. As shown in \figurename~\ref{fig15}(d), the letters are recognizable in the XY cross-section reconstructed using MuTEA-JAD after \SI{24}{\hour}, and the copper-strip features become more continuous after \SI{48}{\hour}. The aluminum support column is also visible at the marked location. In comparison, PoCA fails to resolve the letters even after \SI{72}{\hour}, while MuTEA-PoCA reveals only faint outlines with indistinct strokes and scattered background responses. These results demonstrate the capability of MuTEA-JAD to reconstruct fine structures formed by \SI{2}{\milli\metre}-wide copper strips.

\begin{figure}[htb]
  \centerline{\includegraphics[width=3.5in]{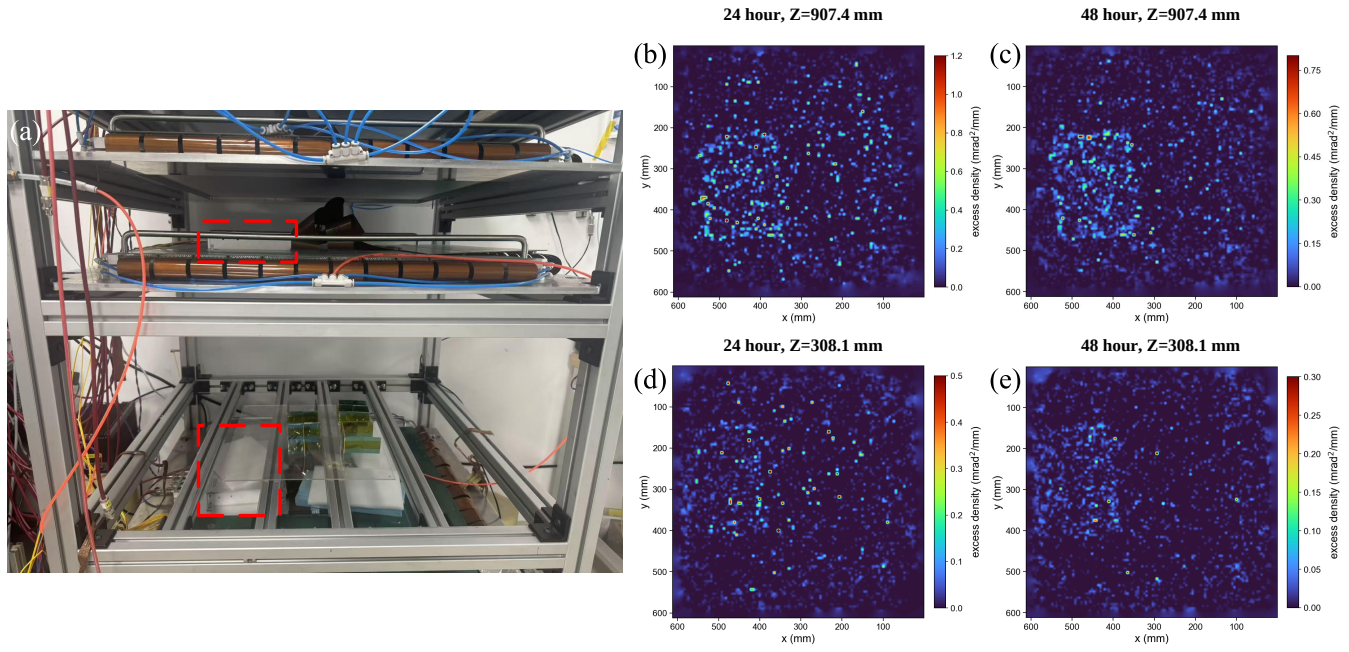}} 
  \caption{MuTEA-JAD reconstruction of aluminum boxes at different depths. (a) Experimental photograph, with the enclosures marked by red dashed boxes. (b, c) XY cross-sections at \(z\) = \SI{907.4}{\milli\metre} after \SI{24}{\hour} and \SI{48}{\hour} of data acquisition, respectively. (d, e) Corresponding XY cross-sections at \(z\) = \SI{308.1}{\milli\metre}.}
  \label{fig16}
\end{figure}

To assess the depth localization, \figurename~\ref{fig16} presents additional XY cross-sections at $z=\SI{907.4}{\milli\metre}$ and $z=\SI{308.1}{\milli\metre}$. The aluminum boxes housing the electronics are marked in the experimental photograph, and the corresponding reconstructed features are visible in the respective cross-sections. These features are clearer after \SI{48}{\hour} of data acquisition than after \SI{24}{\hour}. Their reconstructed transverse and longitudinal positions are consistent with the experimental arrangement, demonstrating the ability of MuTEA-JAD to localize structures in three dimensions.

\subsection{Tungsten Samples With Holes and Slits}

\begin{figure}[htb]
  \centerline{\includegraphics[width=3.6in]{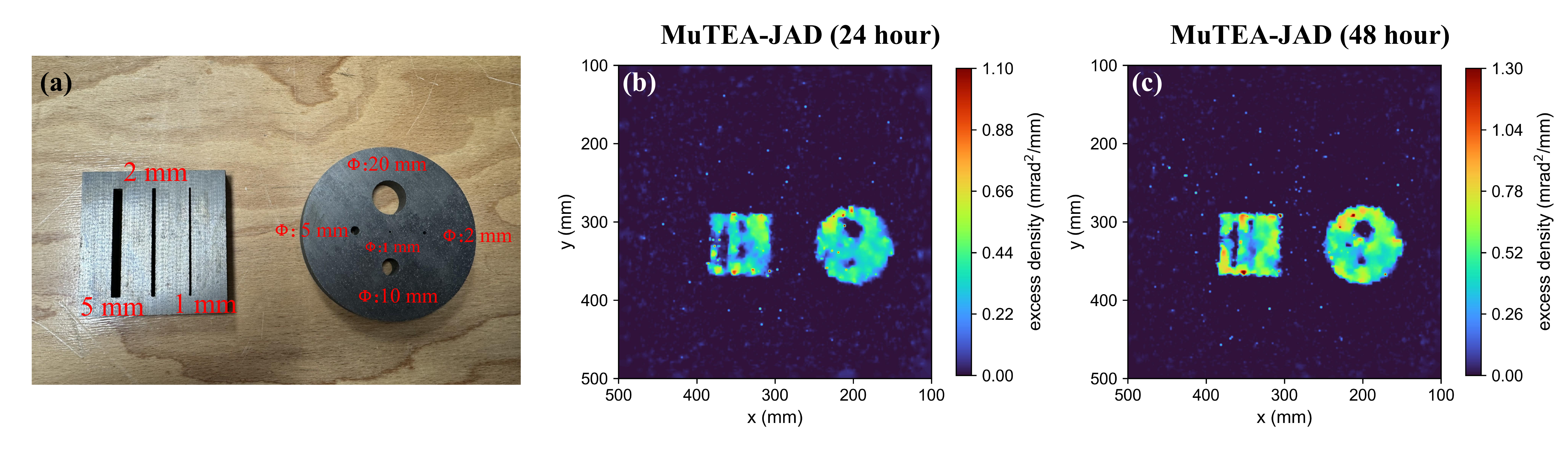}} 
  \caption{Reconstructions of tungsten samples with holes and slits without stainless steel covering plates. (a) Sample photograph; (b, c) MuTEA-JAD reconstructions after \SI{24}{\hour} and \SI{48}{\hour} of data acquisition, respectively. All reconstructed images show XY cross-sections averaged over \(z=\SI{450}{\milli\metre}\text{--}\SI{470}{\milli\metre}\).}
  \label{fig17}
\end{figure}

The tungsten samples with holes and slits were imaged without stainless steel cover plates. After \SI{24}{\hour} and \SI{48}{\hour} of data acquisition, 140122 and 278967 valid muon events were obtained, respectively. \figurename~\ref{fig17} shows the MuTEA-JAD reconstructions of the tungsten samples without stainless steel covering plates. Both sample contours are recognizable after \SI{24}{\hour}, with localized density reductions at some larger holes and slits. After \SI{48}{\hour}, the contours and internal features become more distinct. The \SI{20}{\milli\metre} and \SI{10}{\milli\metre}-diameter holes are clearly distinguishable, while a density reduction is also visible at the \SI{5}{\milli\metre}-diameter hole. The \SI{5}{\milli\metre}-wide slit is largely recovered, and the \SI{2}{\milli\metre}-wide slit is discernible. The experimentally identifiable holes and slits are broadly consistent with the simulation results, with clearer and more continuous internal structures as the number of effective muon events increases.

To further assess the effect of stainless steel covering plates on fine-structure reconstruction, measurements were performed using the same tungsten samples with holes and slits. Data acquisition over \SI{24}{\hour}, \SI{48}{\hour} and \SI{72}{\hour} yielded 138808, 271754 and 406035 effective muon events for reconstruction, respectively.

\begin{figure}[htb]
  \centerline{\includegraphics[width=3.6in]{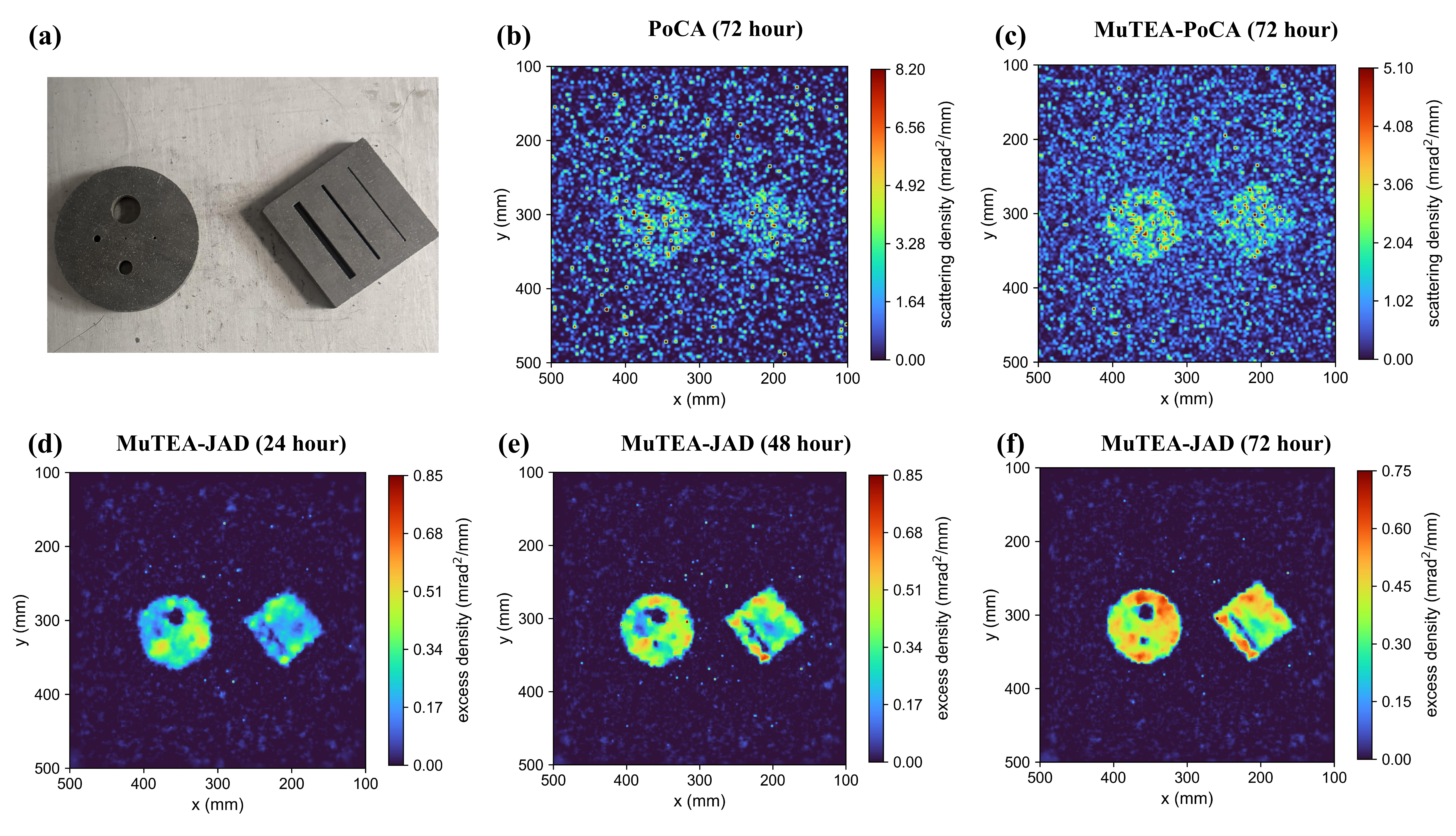}} 
  \caption{Reconstructions of tungsten samples with holes and slits between stainless steel plates for different acquisition times. (a) Sample photograph; (b) PoCA, \SI{72}{\hour}; (c) MuTEA-PoCA, \SI{72}{\hour}; (d–f) MuTEA-JAD, \SI{24}{\hour}, \SI{48}{\hour} and \SI{72}{\hour}, respectively. All reconstructed images show XY cross-sections averaged over \(z=\SI{460}{\milli\metre}\text{--}\SI{480}{\milli\metre}\).}
  \label{fig18}
\end{figure}

Figs.~\ref{fig18}(d)–(f) show the MuTEA-JAD reconstructions of the tungsten samples between stainless steel plates. With \SI{24}{\hour} of data, the outer contours of both samples are recognizable. Four localized low-scattering-density regions are visible within the circular sample, with the region corresponding to the \SI{20}{\milli\metre}-diameter hole being the clearest. A band corresponding to the \SI{5}{\milli\metre}-wide slit is also visible in the square sample. After \SI{48}{\hour}, the four low-scattering-density regions remain visible at the same locations. The \SI{20}{\milli\metre} and \SI{10}{\milli\metre}-diameter holes are easier to distinguish than after \SI{24}{\hour}, and the \SI{5}{\milli\metre}-wide slit becomes more continuous. With \SI{72}{\hour} of data, the two larger holes are clearly distinguishable, and the \SI{5}{\milli\metre}-wide slit is largely recovered. The remaining two low-scattering-density regions are still visible, but their correspondence to the smaller holes cannot be reliably established from the reconstructed images alone.

In comparison, the PoCA and MuTEA-PoCA reconstructions using \SI{72}{\hour} of data show only the approximate locations of the two tungsten samples and faint indications of the \SI{20}{\milli\metre}-diameter hole. Neither method clearly recovers the hole boundaries or slit structures, and numerous scattered responses remain around the targets. These experimental results are broadly consistent with the simulations, indicating that MuTEA-JAD can still recover the sample contours, larger holes and the \SI{5}{\milli\metre}-wide slit despite the additional scattering introduced by stainless steel, although smaller features remain difficult to distinguish.

\section{Conclusion} 
This paper proposed MuTEA-JAD, a three-dimensional scattering-density reconstruction method that combines MuTEA-estimated muon trajectories with a joint angle–displacement statistical model. A four-dimensional Student-\(t\) likelihood accounts for the correlations and heavy-tailed characteristics of the measured observations. Scattering density is estimated by minimizing the regularized negative log-likelihood under a nonnegativity constraint.

Geant4 simulations demonstrate the feasibility of MuTEA-JAD for fine-structure imaging with and without stainless steel shielding. Using \(3.0\times10^5\) simulated tracks, a \SI{5}{\milli\metre}-diameter hole and a \SI{2}{\milli\metre}-wide slit are identifiable without shielding, while a \SI{5}{\milli\metre}-wide slit remains identifiable under stainless steel shielding. The experimental results for the same tungsten samples are broadly consistent with the simulations.

Imaging experiments using a Micromegas-based prototype system further demonstrate the capability of MuTEA-JAD to reconstruct a shielded lead–tungsten character structure, distinguish flour from surrounding sand, and recover unshielded letters formed from \SI{2}{\milli\metre}-wide copper strips after \SI{24}{\hour} of data acquisition. Compared with PoCA and MuTEA-PoCA, MuTEA-JAD provides clearer target contours, more distinct internal structures, and fewer scattered background responses.

These results demonstrate the potential of MuTEA-JAD for material discrimination and millimeter-scale structure imaging. Future work may explore the use of MuTEA-JAD for scattering tomography with accelerator-produced muon beams and develop methods for rapid imaging.

\section*{Acknowledgement}
The authors would like to thank Anshun Zhou, Yong Zhou,
Haibin Fei, Sicheng Wen, Xiaoqi Zhang, Han han, Zhenhua Ye,
and Meizi Jingluo at Jianwei Scientific Instruments (Anhui)
Technology Corporation for their help with the manufacturing
of Micromegas detector.

\IEEEtriggeratref{17}

\end{document}